\documentclass{article}

\usepackage[english]{babel}
\usepackage[letterpaper,top=2cm,bottom=2cm,left=2cm,right=2cm,marginparwidth=1.75cm]{geometry}

\usepackage{mathrsfs}
\usepackage{amsmath}
\usepackage{amssymb}
\usepackage{epsfig}
\usepackage{graphicx}
\usepackage{subfigure}
\usepackage{multirow}
\usepackage{epstopdf}
\usepackage{authblk}
\usepackage{cite}
\def\be{\begin{eqnarray}}
\def\en{\end{eqnarray}}
\def\non{\nonumber\\}

\title{Resonant state $K^*_2(1430)$ in the decays $B \to K\pi P$}
\author{ Zhi-Qing Zhang$^1$\footnote{zhangzhiqing@haut.edu.cn (corresponding author)}, Si-Yang Wang$^2$, Shao-Qin Guo$^1$, Yun-Tao Shi$^1$ } %%
\affil{ \it \small $^1$  School of Physics and Advanced Energy, Henan University of Technology, Zhengzhou, Henan 450001, China, \\
\small $^2$ \it
School of General Education, Huanghe Jiaotong University, Jiaozuo, Henan 454950, China}
\date{\today}

\begin{document}
\maketitle

\begin{abstract}
In this work we study the quasi-two-body decays $B \to \ K^{*}_2 h \to K \pi P (P =\pi, \eta^{(\prime)})$ in the perturbative QCD (PQCD) approach. 
The final-state interactions between the K$\pi$ pair from the $K^*_2$ resonant region are factorized into the two-meson distribution amplitudes (DAs) $\Phi^{\text{D-wave}}_{K\pi}$, which consist of the timelike form factor $F_{K\pi}(s)$ parameterized by the relativistic Breit-Wigner function and the Gegenbauer polynomials.
 We calculate the branching ratios for these quasi-two-body decays, from which one can extract the branching ratios of the corresponding two-body decays
 $B\to K^*_2\pi(\eta,\eta^\prime)$ within the narrow-width approximation. We find that the branching ratios of the decays
$B\to K^{*}_2\pi$ are consistent with the previous PQCD calculations within two-body framework, while those of the decays $B^+\to K^{*0}_2\pi^+$ and $B^0\to K^{*+}_2\pi^-$ are smaller than the available experimental data. A similar situation holds for $B^{0,+}\to K^{*0,+}_2\eta$.  Owing to the constructive interference between amplitudes from $B\to K^*_2\eta_q$ and $B\to K^*_2\eta_s$, the decays
$B^{0,+}\to K^{*0,+}_2\eta^\prime$ yield large branching ratios, which can reproduce the measured data for $B^+\to K^{*+}_2\eta^{\prime}$, whereas a discrepancy of about a factor of two remains for $B^0\to K^{*0}_2\eta^{\prime}$. A sizable negative CP asymmetry for $B^0\to K^{*+}_2\pi^-$ is predicted within the PQCD approach, in agreement with experimental data within uncertainties. For the CP asymmetries of other decays considered, substantial discrepancies between theory and experiment persist and require further clarification. 
\end{abstract}

{\centering\section{INTRODUCTION}\label{intro}}

In recent years, abundant measurements of three-body hadronic decays of $B$ meson, such as $B_{(s)}\to \pi\pi\pi, \pi\pi K$  $,\pi K K ,KKK$ \cite{lhcb1,lhcb2,lhcb3,lhcb4} and $B_s\to J/\Psi(D) KK$ \cite{lhcb5,lhcb6}, have been performed by the LHCb collaboration. Earlier experimental data for such decays were also reported by the BaBar \cite{babar1,babar2,babar3,babar4,babar5,babar6} and Belle collaborations \cite{belle1,belle2,belle3,belle4}. These three-body hadronic $B$ decays have attracted growing research attention for the following reasons. First, these decays involve much more complicated QCD dynamics compared with those in two-body decays, because of entangled nonresonant
and resonant contributions as well as significant final-state interactions. Second, a variety of novel resonant states have been observed in the invariant mass spectra of the final states, which cannot be interpreted within the conventional hadron framework and are thus classified as exotic states. Last but not least, the direct CP violation in these decays can be investigated within both two-body and three-body theoretical frameworks. In the three-body framework, the direct CP asymmetry depends on the invariant mass distributions of meson pairs arising from relevant intermediate resonances, and several large local CP asymmetries have been observed experimentally. In contrast, under the two-body framework with the resonance masses fixed, the direct CP violation is just a number and cannot capture the dynamical effects encoded in intermediate resonances and the phase-space dependence.

In particular, many of these three-body decays are dominated by low-energy resonant states, which couple to the $\pi\pi$, $K\pi$, and $KK$ channels, and are recognized as quasi-two-body decays. Extensive theoretical studies have been devoted to such quasi-two-body decays mediated by scalar and vector resonances. In this work, we would like to investigate the decay processes $B \to K^*_2(1430)P \to K\pi P$ with $P=\pi, \eta^{(\prime)}$ in the perturbative QCD (PQCD) approach, focusing specifically on the intermediate tensor meson resonance $K^*_2(1430)$. Related studies can be found in Refs. \cite{Liya,Fang,Zouzt}. Since the tensor meson cannot be created from the $(V\pm A), (S\pm P)$ and tensor current, the factorizable amplitude with a tensor meson emitted vanishes. So these decays are expected to have small branching ratios and are even forbidden within the naive factorization (NF) approach. However, several channels in $B\to K^*_2(1430)\pi(\eta^{(\prime)})$ exhibit large experimentally measured branching ratios, nearly all lying above existing theoretical predictions, including the PQCD calculations. Furthermore, there are also substantial discrepancies between the data and various theoretical predictions for the CP asymmetries. Very recently, LHCb remeasured the decay $B^+\to K^{*0}_2(1430)\pi^+$, updating the earlier BaBar measurements \cite{babar4}
\be
Br(B^+\to K^{*0}_2(1430)\pi^+)=(5.6^{+2.2}_{-1.5})\times10^{-6}, \quad A_{CP}(B^+\to K^{*0}_2(1430)\pi^+)=(5^{+29}_{-24})\%,
\en
and obtained \cite{lhcbnew}
\be
Br(B^+\to K^{*0}_2(1430)\pi^+)=(3.9\pm0.66)\times10^{-6},\quad  A_{CP}(B^+\to K^{*0}_2(1430)\pi^+)=(-8.4\pm19.2)\%.
\en
One can find that the branching ratio moves towards the theoretical predictions and the sign of the CP asymmetry is opposite to the earlier measurement. 
In this work, we will study the decays 
$B \to K^*_2(1430)P \to K\pi P$ under a quasi-two-body framework with the two-meson DAs $\Phi^{\text{D-wave}}_{K\pi}$ introduced. Not only can we obtain the branching fractions of the corresponding two-body decays $B \to K^*_2(1430)P$ via the narrow-width approximation, but we can also extract the branching ratios and CP asymmetries of these three-body decays in various localized regions of $K\pi$ phase space. 
To date, multiple theoretical frameworks based on symmetry principles and factorization theorems have been developed to study three-body hadronic $B$ meson decays. Symmetry-based approaches include U-spin symmetry \cite{Bhat,Gronau,xu}, isospin symmetry, and $SU(3)$ flavor symmetry \cite{Gronau2,Engelhard,Imbeault,He}, as well as the factorization-assisted topological-diagram amplitude (FAT) approach \cite{Zhou,Zhou1}. Representative factorization-based methods include the QCD-improved factorization approach \cite{Krankl,Cheng,Li,Cheng2007,Klein} and the PQCD approach \cite{zhao,zhang,zhang2,Liy,wangwf}. The factorization theorem for quasi-two-body $B$ decays holds approximately under the kinematic condition that two final-state hadrons move collinearly while the third bachelor hadron recoils independently. Based on this quasi-two-body decay mechanism, two-meson DAs
can effectively encapsulate the strong interaction dynamics between the two collinear hadrons in the resonant kinematic region.

The remainder of this paper is organized as follows. Section II elaborates on the PQCD theoretical framework for quasi-two-body $B$ meson decays, including the definitions of relevant kinematic variables and the parametrization of twist-2,3 D-wave $K\pi$ pair DAs. The analytical expressions for the individual Feynman amplitudes and the total amplitudes for these decays are also derived in this section and collected in the Appendix. Section III presents our numerical results and the corresponding  discussions. Finally, Section IV summarizes the main conclusions of this work. 

{\centering\section{THE FRAMEWORK }}
In the framework of the PQCD approach for the quasi-two-body decays $B \to \ K^{*}_2 P\rightarrow K \pi P$, the amplitude can be written as \cite{Chen:2002th,Chen:2004az}
\be
\mathcal{A}=\Phi_{B} \otimes H \otimes \Phi^{\text{D-wave}}_{K\pi} \otimes \Phi_{P},
\en
where $\Phi_{B}(\Phi_{P})$ denotes the DAs of the initial (final bachelor) meson, $\Phi^{\text{D-wave}}_{K\pi}$ represents the D-wave $K\pi$ pair DAs, and
$\otimes$ denotes the convolution integrations over the parton momenta. Similar to the two-body decay case, the evolution of the hard kernel $H$ for the $b$ quark decay is calculable perturbatively and starts with the diagrams of single hard gluon exchange. The nonperturbative dynamics is absorbed into those DAs $\Phi_{B}, \Phi_{P}$ and $\Phi^{\text{D-wave}}_{K\pi}$.

In the rest frame of the $B$ meson, we denote the $B$ meson momentum as $p_{B}$, the $K (\pi)$ meson momentum as $p_1 (p_2)$, and the bachelor meson $P$ momentum as $p_3$ in light-cone coordinates 
\be
%gin{gather}
   p_{B}&=&\frac{m_{B}}{\sqrt{2}}\left(1,1, \mathbf{0}_{\mathrm{T}}\right), \quad p=\frac{m_{B}}{\sqrt{2}}\left(1, \eta, \mathbf{0}_\mathrm{T}\right), \quad p_3=\frac{m_{B}}{\sqrt{2}}\left(0, 1-\eta, \mathbf{0}_\mathrm{T}\right), \\
   p_1&=&\frac{m_{B}}{\sqrt{2}}\left(\zeta,(1-\zeta) \eta, \mathbf{p}_{1\mathrm{T}}\right), \quad p_2=\frac{m_{B}}{\sqrt{2}}\left(1-\zeta, \zeta \eta, \mathbf{p}_{2\mathrm{T}}\right), \label{p12}
\en
%d{gather}
where $\eta=\omega^2/m_{B}^2$, and $\zeta$ is the momentum fraction for the kaon meson. The momenta of the light quarks in the $B$ meson, the $K^*_2$ meson and the bachelor meson $P$ are defined as $k_B, k$ and $k_3$, respectively
\begin{equation}
    k_B=\left(0,x_B p^-_B, \mathbf{k}_{B\mathrm{T}}\right), \quad k=\left(z p^{+}, 0, \mathbf{k}_{\mathrm{T}}\right), \quad k_3=\left(0, x_3 p_3^{-}, \mathbf{k}_{3\mathrm{T}}\right),
\end{equation}
where $x_B$, $z$ and $x_3$ are the corresponding momentum fractions.

{\centering\subsection{WAVE FUNCTIONS }}

In the course of the PQCD calculations, the necessary inputs contain the DAs, which are constructed via the nonlocal matrix elements. 
The $D$-wave $K\pi$ pair DAs have similar behavior to the $P$-wave ones and are defined as \cite{Zouzt}
\begin{equation}
\Phi_{K \pi}^{D\text {-wave }}=\frac{1}{\sqrt{2 N_c}}\left[p\hspace{-1.5truemm}/ \phi^0(z)+\omega \phi^s(z)+\frac{p\hspace{-1.5truemm}/_1 p\hspace{-1.5truemm}/_2- p\hspace{-1.5truemm}/_2 p\hspace{-1.5truemm}/_1}{\omega(2 \zeta-1)} \phi^t(z)\right].
\end{equation}
The light-cone distribution amplitudes (LCDAs) $\phi^0(z)$ and $\phi^{s,t}(z)$ contribute at twist-2 and twist-3, respectively. It is noticed that here the $K\pi$ system has similar asymptotic DAs to those for the tensor meson $K^*_2(1430)$, but replacing the tensor decay constants with the timelike form factor,  
\begin{equation}
\begin{aligned}
\phi^0(z) & =\sqrt{\frac{2}{3}}\frac{9 F_{K \pi}(\omega)}{\sqrt{2 N_c}} z(1-z)\left[a_{K^*_2}(2z-1)\right] P_2(2 \zeta-1), \\
\phi^s(z) & =-\sqrt{\frac{2}{3}}\frac{9 F_s(\omega)}{4 \sqrt{2 N_c}}\left[a_{K^*_2}(1-6z+6z^2)\right] P_2(2 \zeta-1), \\
\phi^t(z) & =\sqrt{\frac{2}{3}}\frac{9 F_t(\omega)}{4 \sqrt{2 N_c}}\left[a_{K^*_2}(2z-1)(1-6z+6z^2)\right] P_2(2 \zeta-1),
\end{aligned}
\end{equation}
where the Legendre polynomial $P_2(2\zeta-1)=1-6\zeta+6\zeta^2$ and the Gegenbauer moment is taken as $a_{K^*_2}=0.6$ \cite{Zouzt}. The longitudinal and transverse timelike form factors, that is, $F_{K \pi}(\omega)$ and $F_{s,t}(\omega)$, are related to each other through the relation
\be 
F_{s,t}(\omega)\approx\frac{f^T_{K^*_2}}{f_{K^*_2}}F_{K\pi}(\omega),
\en
where $f^{(T)}_{K^*_2}$ is the vector (tensor) decay constant of the tensor resonance $K^*_2(1430)$. The timelike form factor
$F_{K\pi}(\omega)$ can be  
described by the relativistic Breit-Wigner (RBW) model \cite{aaij,rbw2,rbw3}
\begin{equation}
	F_{K \pi}\left(\omega\right)=\frac{m_{K^*_2}^2}{m_{K^*_2}^2-\omega^2-i m_{K^*_2} \Gamma\left(\omega\right)},
\end{equation}
with the invariant mass-dependent width $\Gamma(\omega)$ being defined as
\begin{equation}
	\Gamma(\omega)=\Gamma_{K^*_2}\frac{m_{K^*_2}}{\omega}\left(\frac{\left|\overrightarrow{p_1}\right|}{\left|\overrightarrow{p_0}\right|}\right)^{5} \frac{\left(\left|\overrightarrow{p_0}\right| r_{B W}\right)^4+3\left(\left|\overrightarrow{p_0}\right| r_{B W}\right)^2+9}{\left(\left|\overrightarrow{p_1}\right| r_{B W}\right)^4+3\left(\left|\overrightarrow{p_1}\right| r_{B W}\right)^2+9},
\end{equation}
where $|\overrightarrow{p}_1|$ is the magnitude of the momentum for the daughter meson $K$ or $\pi$ in the $K^*_2$ meson rest frame defined in the next subsection,
and $|\overrightarrow{p_0}|$ is the value of $|\overrightarrow{p_1}|$ at $\omega = m_{K^{*}_2}$.  The barrier radius $r_{BW} = 4.0 GeV^{-1}$ is adopted as in Refs.\cite{aaij,rbw2,rbw3}.

The LCDAs for the light pseudoscalar mesons $\pi,\eta^{(\prime)}$ up to twist-3 have been well determined in numerous studies, particularly lattice QCD simulations. The relevant expressions can be found in our earlier work \cite{zhao}. 
We adopt the Gegenbauer moments $a^\pi_2=0.258\pm0.087, a^\pi_4=0.122\pm0.055$ from the lattice QCD results \cite{huaj}, which differ from the set $a^\pi_2=0.44, a^\pi_4=0.25$ used in the previous PQCD calculations \cite{Zouzt1}. 

{\centering\subsection{ Analytic formulae } \label{formu}}

For the quasi-two-body decays $B \to \ K^{*}_2 P\to K \pi P$, the effective Hamiltonian relevant to the $b \to s$ transition is given by \cite{heff}
\begin{equation}
\begin{aligned}
H_{e f f}= & \frac{G_F}{\sqrt{2}}\left\{ V_{ub} V_{us}^*\left[C_1(\mu) O_1(\mu)+C_2(\mu) O_2(\mu)\right]-\sum_{i=3 \sim 10} V_{t b} V_{t s}^* C_i(\mu) O_i(\mu)\right\}+H . c .,
\end{aligned}
\end{equation}
where $G_F \simeq 1.166 \times 10^{-5} \mathrm{GeV}{ }^{-2}$ is the Fermi coupling constant, and $V_{q b} V_{qs}^*$, $V_{t b} V_{t s}^*$ denote products of the Cabibbo-Kobayashi-Maskawa (CKM) matrix elements. The scale $\mu$ separates the effective Hamiltonian into two distinct parts: the Wilson coefficients $C_i$ and the local four-quark operators $O_i$. The local four-quark operators for $b\to s$ transition take the form

\begin{figure}[htbp]
\centering
        \includegraphics[width=1\textwidth]{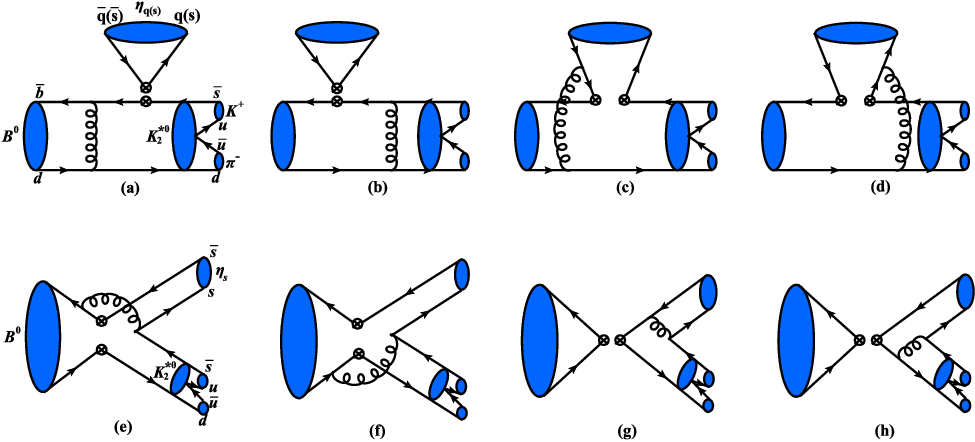}
          \caption{Leading-order Feynman diagrams for the decay $B^0 \rightarrow K^{*0}_2\eta \rightarrow K^{+}\pi^- \eta$, with the $K^{*0}_2$ meson picking up the spectator quark. Here $\eta_q=\frac{u\bar u+d\bar d}{\sqrt{2}}$ and $\eta_s=s\bar s$. }
        \label{feynman1}
   \end{figure}
\begin{equation}
\begin{aligned}
    O_1^{(q)} & =\left(\bar{s}_i q_j\right)_{V-A}\left(\bar{q}_j b_i\right)_{V-A}, & O_2^{(q)} &=\left(\bar{s}_i q_i\right)_{V-A}\left(\bar{q}_j b_j\right)_{V-A}, \\
O_3 & =\left(\bar{s}_i b_i\right)_{V-A} \sum_q\left(\bar{q}_j q_j\right)_{V-A}, & O_4 &=\left(\bar{s}_i b_j\right)_{V-A} \sum_q\left(\bar{q}_j q_i\right)_{V-A}, \\
O_5 & =\left(\bar{s}_i b_i\right)_{V-A} \sum_q\left(\bar{q}_j q_j\right)_{V+A}, & O_6 &=\left(\bar{s}_i b_j\right)_{V-A} \sum_q\left(\bar{q}_j q_i\right)_{V+A}, \\
O_7 & =\frac{3}{2}\left(\bar{s}_i b_i\right)_{V-A} \sum_q e_q\left(\bar{q}_j q_j\right)_{V+A}, & O_8 &=\frac{3}{2}\left(\bar{s}_i b_j\right)_{V-A} \sum_q e_q\left(\bar{q}_j q_i\right)_{V+A}, \\
O_9 & =\frac{3}{2}\left(\bar{s}_i b_i\right)_{V-A} \sum_q e_q\left(\bar{q}_j q_j\right)_{V-A}, & O_{10} &=\frac{3}{2}\left(\bar{s}_i b_j\right)_{V-A} \sum_q e_q\left(\bar{q}_j q_i\right)_{V-A},
\label{operator}
\end{aligned}
\end{equation}
where $i$ and $j$ denote color indices. Here $V \pm A$ refers to the Lorentz structures $\gamma_\mu\left(1 \pm \gamma_5\right)$. 
Figure \ref{feynman1} shows the typical leading-order Feynman diagrams for the quasi-two-body
decays $B \rightarrow \ K^{*}_2 P\rightarrow K \pi P$, where we use
$B^0\to K^{*0}_2\eta \to K^{+}\pi^{-} \eta$ as an illustrative example. 

\begin{figure}[htbp]
	\centering
	\includegraphics[width=0.8\textwidth]{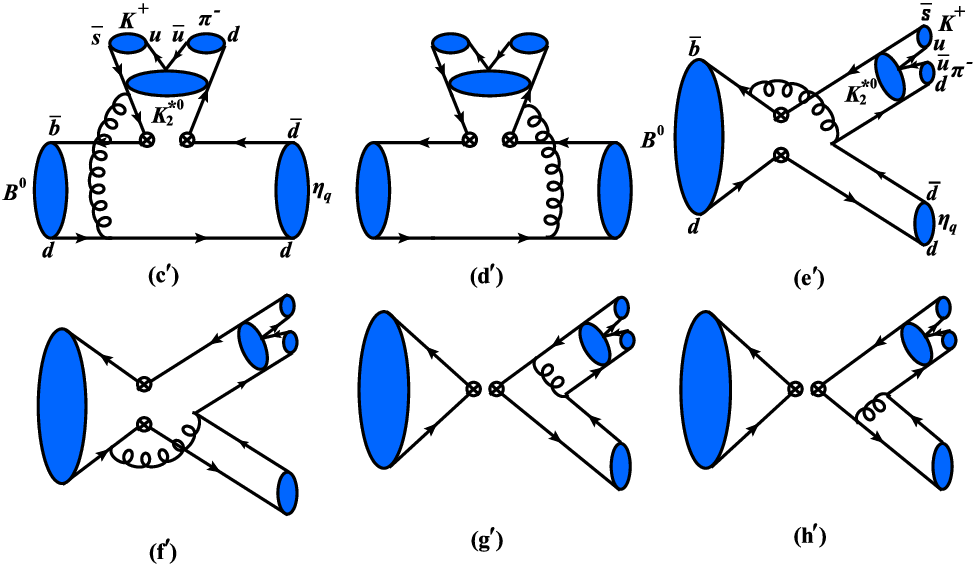}
	
	\caption{Leading-order Feynman diagrams for the decay $B^0 \rightarrow K^{*0}_2\eta \rightarrow K^{+}\pi^- \eta$, with the $\eta$ meson picking up the spectator quark. }
	\label{feynman2}
\end{figure}   

By exchanging the positions of $K^*_2$ and $\eta$ in Figure \ref{feynman1}, one can obtain the new Feynman diagrams illustrated in Figure \ref{feynman2}. Note that the factorizable emission diagrams do not contribute in this case, because a tensor meson cannot be produced through $(V\pm A), (S\pm P)$ or tensor current. In addition to the nonfactorizable emission diagrams shown in Figure \ref{feynman2} $(c^\prime, d^\prime)$, there exist additional nonfactorizable and factorizable annihilation diagrams, as shown in
Figure \ref{feynman2} $(e^\prime, f^\prime)$ and $(g^\prime, h^\prime)$, respectively. The analytical expressions for the amplitudes, corresponding to the Feynman diagrams in Figures \ref{feynman1} and \ref{feynman2}, along with the total amplitude for each decay considered, are given in Appendix A.

Then the differential decay rate can be described as
\begin{equation}
    \frac{d \mathcal{B}}{d \omega^2}=\tau_{B} \frac{\left|\vec{p}_1\right|\left|\vec{p}_3\right|}{64 \pi^3 m_B^3}\left|\mathcal{A}\right|^2,
    \label{bran}
\end{equation}
where $\tau_{B}$ is the mean lifetime of the $B$ meson, and the kinematic variables
$\left|\vec{p}_1\right|$ and $\left|\vec{p}_3\right|$ denote the magnitudes of the momenta of the $K$ meson and the bachelor meson $P$ in the $K \pi$ pair center-of-mass frame,
\begin{equation}
\begin{aligned}
\left|\vec{p}_1\right| & =\frac{1}{2} \sqrt{\left[\left(m_K^2-m_\pi^2\right)^2-2\left(m_K^2+m_\pi^2\right)\omega^2+\omega^4\right] / \omega^2}, \\
\left|\vec{p}_3\right| & =\frac{1}{2} \sqrt{\left[\left(m_{B}^2-m_\pi^2\right)^2-2\left(m_{B}^2+m_\pi^2\right) \omega^2+\omega^4\right] / \omega^2}.
\end{aligned}
\end{equation}

{\centering\section{NUMERICAL RESULTS }}

The input parameters used in our numerical calculations are summarized as follows: the QCD scale, masses, decay constants and widths are in $\mathrm{GeV}$, while the $B$ meson lifetime is in ps \cite{pdg24},
\begin{equation}
\begin{aligned}
&\Lambda_{Q C D} =0.25, m_{B}=5.28, m_b =4.183, m_{K^{\pm}}=0.494, m_{K^0}=0.498,\\
&m_{\pi^{\pm}}=0.140, m_{\pi^0} =0.135, m_{K^{*0}_2}=1.432, m_{K^{*\pm}_2}=1.427, \\
&f_{B}=0.19, f_{K^*_2}=0.118\pm0.005, f^T_{K^*_2}=0.077\pm0.014,\\
&\Gamma_{K^{* 0}_2}=0.109, \Gamma_{K^{*\pm}_2}=0.100, \tau_{B^+}=1.638, \tau_{B^0}=1.517.
\end{aligned}
\end{equation}
As to the CKM matrix elements, we employ the Wolfenstein parametrization with the input parameters\cite{pdg24}
\begin{equation}
\begin{aligned}
& \lambda=0.22501\pm0.00068, \quad A=0.826^{+0.016}_{-0.015}, \\
& \bar{\rho}=0.159\pm0.0094, \quad \bar{\eta}=0.3523^{+0.0073}_{-0.0071}.
\end{aligned}
\end{equation}
Integrating the differential branching ratio of Eq. (\ref{bran}) over the
entire $K\pi$ invariant-mass range $\left(m_K+m_\pi\right) \leq \omega \leq (m_{B}-m_P)$,
we arrive at the branching ratios for these quasi-two-body decays as
\be
Br\left(B^+ \to K^{*0}_2 \pi^{+} \rightarrow  K^+ \pi^- \pi^+\right) & = & \left( 4.36_{-0.17-1.33-0.30}^{+0.13+1.56+0.33}  \right)\times 10^{-7}, \label{btok20piz}\\
Br\left(B^+ \to \ K^{*+}_2 \pi^{0}\rightarrow K^{0}\pi^+ \pi^{0}\right) & =  & \left(2.63_{-0.43-0.80-0.17}^{+0.70+0.96+0.17} \right)\times 10^{-7}, \\
Br\left(B^0 \to K^{*+}_2 \pi^{-} \rightarrow K^{0}\pi^+ \pi^{-}\right) & = & \left( 3.46_{-0.07-1.06-0.13}^{+0.10+1.26+0.27}   \right)\times 10^{-7},\\
Br\left(B^0 \to K^{*0}_2 \pi^{0} \rightarrow K^{+}\pi^- \pi^{0}\right) & = & \left( 2.86_{-0.33-0.86-0.13}^{+0.57+0.93+0.00}  \right)\times 10^{-7}, \\
Br\left(B^0 \to K^{*0}_2 \eta \rightarrow K^{+}\pi^- \eta\right) & = & \left( 4.19_{-0.86-1.26-0.50}^{+1.60+1.53+0.23}  \right)\times 10^{-7}, \\
Br\left(B^0 \to K^{*0}_2 \eta^\prime \rightarrow K^{+}\pi^- \eta^\prime\right) & = & \left( 9.48_{-3.06-2.90-1.48}^{+4.95+3.42+0.46}  \right)\times 10^{-6}, \\
Br\left(B^+ \to K^{*+}_2 \eta \rightarrow K^{0}\pi^+ \eta\right) & = & \left( 4.49_{-0.83-1.36-0.57}^{+1.53+1.60+0.27}  \right)\times 10^{-7}, \\
Br\left(B^+ \to K^{*+}_2 \eta^\prime \rightarrow K^{0}\pi^+ \eta^\prime\right) & = & \left( 8.95_{-2.83-2.74-1.36}^{+4.69+3.23+0.48}  \right)\times 10^{-6}, 
\label{btok2zpif}
\en
where the first error arises from the uncertainty of the $B$ meson shape parameter $\omega_{B}=0.4\pm0.04$ GeV, the second error originates
from the Gegenbauer coefficient in the $K \pi$ pair DAs
$a_{K^*_2}=0.6\pm 0.1$, and the last one is induced by varying the hard scale $t$ from $0.8t$ to $1.2t$ (with $1/b_i$ fixed) and the
QCD scale $\Lambda_{QCD}=0.25 \pm 0.05$ GeV, which characterize the next-to-leading-order effect in the PQCD approach.
One can see that the first two errors, i.e., the uncertainties of the hadronic wave functions, dominate the total uncertainty. The uncertainties arising from the decay constants and lifetimes of the relevant mesons, as well as the Wolfenstein parameters, are very small and have been neglected.

Within the narrow-width approximation, the branching ratio of each quasi-two-body decay can be related to that of
the corresponding two-body decay using a simple formula. Taking the decay $B^+ \to \ K^{*+}_2\pi^0\rightarrow\ K^{0}\pi^+ \pi^{0}$ as an example, the formula
reads
\be
Br\left(B^+ \rightarrow \ K^{*+}_2 \pi^{0} \rightarrow \ K^{0}\pi^+ \pi^{0} \right)
= Br\left(B^+ \rightarrow  \ K^{*+}_2 \pi^{0}\right) \cdot Br\left(K^{*+}_2 \rightarrow K^{0} \pi^{+}\right).
\en
From the PDG \cite{pdg24}, the branching ratio of the decay $K^*_2\to K\pi$ is given as $(49.9\pm1.2)\%$. Here we assume isospin conservation for the strong decay $K^*_2\to K\pi$, namely
\begin{equation}
	\begin{gathered}
		\frac{\Gamma\left(K^{* 0}_2 \rightarrow K^{+} \pi^{-}\right)}{\Gamma\left(K^{* 0}_2 \rightarrow K \pi\right)}=2 / 3, \quad
		\frac{\Gamma\left(K^{*+}_2 \rightarrow K^0 \pi^{+}\right)}{\Gamma\left(K^{*+}_2 \rightarrow K \pi\right)}=2 / 3.
	\end{gathered}
\end{equation}

\begin{table}[h]
	\caption{The CP-averaged branching ratios $(\times10^{-6})$ for the two-body decays $B \to  K^{*}_2\pi(\eta^{(\prime)})$. The errors are the same as those given in Eqs.(\ref{btok20piz})$\sim$ (\ref{btok2zpif}).}
	\centering
	\renewcommand\arraystretch{2}
	\begin{tabular}{cccccc}
		\hline
		Decay modes  &  This Work  & Previous PQCD \cite{Zouzt1}  &  QCDF \cite{Cheng2010} &  ISGW2 \cite{kim} & Expt. \cite{pdg24} \\ \hline
		$B^{+} \to K^{*0}_2 \pi^+$  &  $ 1.31_{-0.05-0.40-0.09}^{+0.04+0.47+0.10}$
		&  $ 0.9_{-0.3}^{+0.4} $
		&  $3.1^{+8.3}_{-3.1}$ & ... & $5.6^{+2.2}_{-1.5}$\\ \hline
		$B^{+} \to K^{*+}_2 \pi^{0}$  &   $ 0.79_{-0.13-0.24-0.05}^{+0.21+0.29+0.05}$ & $0.4_{-0.2}^{+0.2}$
		&  $2.2^{+4.7}_{-1.9}$  &$0.090$ & ...\\ \hline
		$B^{0} \to K^{*+}_2\pi^{-}$  &  $1.04_{-0.02-0.32-0.04}^{+0.03+0.38+0.08}$&  $1.0_{-0.3}^{+0.4}$
		& $3.3^{+8.5}_{-3.2}$  & ... & $3.65\pm0.34$\\ \hline
		$B^{0} \to K^{* 0}_2\pi^{0}$&  $0.86_{-0.10-0.26-0.04}^{+0.17+0.28+0.00}$&$0.6_{-0.2}^{+0.3}$
		& $1.2^{+4.3}_{-1.3}$ & $0.084$ & $<4.0$\\ \hline\hline
		$B^{+} \to K^{*+}_2 \eta$  &  $ 1.26_{-0.26-0.38-0.15}^{+0.48+0.46+0.07}$& $ 0.8_{-0.3}^{+0.4} $
		&  $6.8^{+13.5}_{-8.7}$ & $0.031$ & $9.1\pm3.0$\\ \hline
		$B^{+} \to K^{*+}_2 \eta^\prime$  &  $ 28.51_{-9.19-8.72-4.44}^{+14.89+10.29+1.37}$
		&  $ 12.7_{-0}^{+0.4} $
		&  $12.1^{+8.3}_{-3.1}$ & $1.41$ & $28\pm5$\\ \hline
		$B^{0} \to K^{*0}_2 \eta$  &  $ 1.35_{-0.25-0.41-0.17}^{+0.46+0.48+0.08}$
		&  $ 1.0_{-0.3}^{+0.4} $
		&  $6.6^{+13.5}_{-8.7}$ & ... & $9.6\pm2.1$\\ \hline 
		$B^{0} \to K^{*0}_2 \eta^\prime$  &  $ 26.91_{-8.50-8.23-4.08}^{+14.09+9.70+1.43}$
		&  $ 11.6_{-0.3}^{+0.4} $&  $12.4^{+21.3}_{-12.4}$      & $1.30$ & $13.7\pm3.2$\\ \hline
		\hline
	\end{tabular}
	\label{tabbran}
\end{table}
Some comments are in order.
\begin{itemize}
\item
%\footnote{The tensor meson cannot be produced via the local $(V\pm A)$ or tensor currents.} 
For the decays $B^{+} \to K^{*0}_2 \pi^{+}$ and $B^{0} \to K^{* +}_2\pi^{-}$, the branching ratios calculated within the PQCD approach are larger than the results obtained under the NF hypothesis \cite{kim} by one order of magnitude or even more. This is because the factorizable emission diagrams with a tensor meson emitted are prohibited,
and penguin annihilation diagrams are omitted in the NF approach. To accurately predict the branching ratios of these decays, nonfactorizable and annihilation type amplitudes must be evaluated in a framework beyond the NF method. Nevertheless, our predictions, as well as previous PQCD calculations in the two-body framework, lie below the present experimental data, and the latest LHCb measurement for the decay $B^{+} \to K^{*0}_2 \pi^{+}$ alleviates the tension.  Results from the QCD factorization (QCDF) approach, which includes sizable nonfactorizable contributions arising from vertex, penguin and spectator corrections, can accommodate the data. Note that the contributions from nonfactorizable emission diagrams are suppressed by the small Wilson coefficients $C_3$ and $C_5$, the dominant contribution originates from penguin annihilation diagrams at leading order. To interpret the experimental data, higher-order contributions, including vertex corrections, quark loops, and magnetic penguins, need to be incorporated. We leave these effects for future work.
\item  In contrast to the decays $B^0\to K^{*+}\pi^-$ and $B^+\to K^{*0}_2\pi^+$, the channels $B^0\to K^{*0}_2\pi^0$ and $B^+\to K^{*+}\pi^0$ receive extra amplitudes from factorizable and nonfactorizable $\pi^0$ emission diagrams, i.e., $\mathcal{F}_{eK^*_2}$ and $\mathcal{M}_{eK^*_2}$, which render their branching ratios comparable to those of the former two decay modes. If these two contributions are switched off, the branching ratios of the decays  $B^0\to K^{*0}_2\pi^0$ and $B^+\to K^{*+}\pi^0$ would drop to $6.53\times10^{-7}$ and $5.84\times10^{-7}$, respectively. Furthermore, one can define the following ratios to explore the deviations from the isospin limit
\be
R_1=\frac{\tau_{B^0}}{\tau_{B^+}}\frac{Br(B^+\to K^{*0}_2\pi^+)}{Br(B^0\to K^{*+}_2\pi^-)},\quad R_2=\frac{Br(B^+\to K^{*+}_2\pi^0)}{Br(B^+\to K^{*0}_2\pi^+)},\quad R_3=\frac{Br(B^0\to K^{*0}_2\pi^0)}{Br(B^0\to K^{*+}_2\pi^-)}.
\en
In the isospin limit, if we ignore the CKM suppressed tree diagrams and electroweak penguins, $R_1=1.0, R_2=0.5, R_3=0.5$. Deviations from the standard model predictions could reveal hints of new physics, such as a large tree or electroweak penguin operator contribution.
Using the predictions in Table \ref{tabbran}, we have the ratios $R_1=1.17\pm0.61, R_2=0.60\pm0.35, R_3=0.83\pm0.45$. A sizable deviation appears for $R_3$, which originates from the relatively large tree level contribution. So a large direct CP violation is expected for the decay $B^0\to K^{*0}_2\pi^0$. From the current experimental data, one can only obtain $R_1=1.42\pm0.57$, which is updated to $R_1=1.07\pm0.21$ with the latest LHCb measurement.  
\item  The amplitudes from $B^{+(0)}\to K^{*+(0)}_2\eta_q$ and $B^{+(0)}\to K^{*+(0)}_2\eta_s$ interfere constructively for the decay $B^{+(0)}\to K^{*+(0)}_2\eta^\prime$, but destructively for $B^{+(0)}\to K^{*+(0)}_2\eta$, which results in much larger branching ratio for the decay $B^{+(0)}\to K^{*+(0)}_2\eta^\prime$ compared with that of $B^{+(0)}\to K^{*+(0)}_2\eta$. In our predictions, this mechanism yields a difference of roughly a factor of $20$ between the branching ratios of these two pairs of decays, while the present data give only about a factor of $3.1(1.4)$. A similar mechanism leads to a factor of $30(50)$ between the branching ratios of the decays $B^{+(0)}\to K^{+(0)}\eta^\prime$ and $B^{+(0)}\to K^{+(0)}\eta$. However, the behavior is completely opposite for the $K\pi$ S-wave and P-wave cases: $Br(B^{+(0)}\to K^{*+(0)}\eta)$ is larger than $Br(B^{+(0)}\to K^{*+(0)}\eta^\prime)$ by a factor of about $4.0 (5.7)$, and $Br(B^{+(0)}\to K^{*+(0)}_0(1430)\eta)$ is larger than $Br(B^{+(0)}\to K^{*+(0)}_0(1430)\eta^\prime)$ by a factor of about $3.5 (1.7)$. This manifests that the mesons $K, K^*, K^*_0(1430)$ and  $K^*_2(1430)$ possess distinctly different nonperturbative dynamical properties in these $B$ meson decays.
% as well as $\langle 0|j^\mu|T\rangle=0$ with $j^\mu$ referring to the $(V\pm A)$ or $(S\pm P)$ and $T$ being a tensor meson.
\item All available theoretical calculations suggest that $B^+\to K^{*+}_2\eta^{(\prime)}$ and $B^0\to K^{*0}_2\eta^{(\prime)}$ have comparable branching ratios, because the corresponding Feynman diagrams can be obtained from one another by exchanging $u$ and $d$ quarks. The same holds for the cases where $K^*_2$ is replaced by $K,K^*$ and $K^*_0(1430)$ in these two pairs of decays, and this feature has been confirmed by experiments. For example, $Br(B^+\to K^{+}\eta^{\prime})=(7.04\pm0.25)\times10^{-5}$ and $Br(B^0\to K^{0}\eta^{\prime})=(6.6\pm0.4)\times10^{-5}$,  $Br(B^+\to K^{*+}_0(1430)\eta^{\prime})=(5.2\pm2.1)\times10^{-6}$ and $Br(B^0\to K^{*0}_0(1430)\eta^{\prime})=(6.3\pm1.6)\times10^{-6}$ are close to each other, respectively. Although $Br(B^+\to K^{*+}_2\eta)$ and $Br(B^0\to K^{*0}_2\eta)$ from the current PDG values are close to each other, $Br(B^+\to K^{*+}_2\eta^{\prime})$ is about twice $Br(B^0\to K^{*0}_2\eta^{\prime})$. So we recommend that these two decays be remeasured experimentally. 
\item Although our predictions for the branching ratios of $B^+\to K^{*+}_2\eta$ and $B^0\to K^{*0}_2\eta$ are consistent with the earlier PQCD calculations within uncertainties, they are substantially smaller than the QCDF results and the PDG data. This may indicate the importance of higher-order corrections for these two decay modes.   
\end{itemize}

\begin{figure}[h]
\centering
    \begin{minipage}[t]{0.42\textwidth}
        \centering
        \includegraphics[width=1\textwidth]{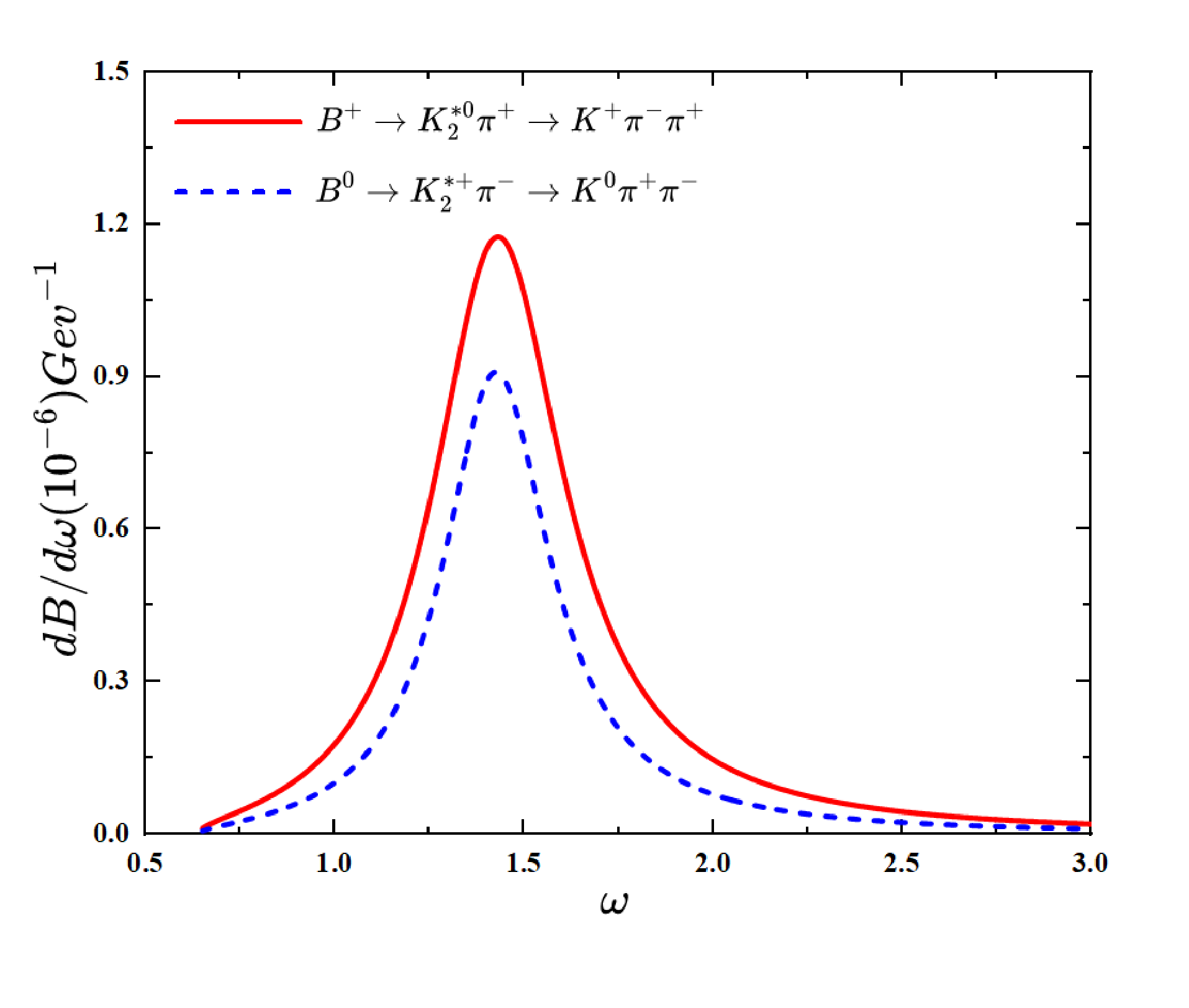}
        \centerline{(a)}
    \end{minipage}
    \begin{minipage}[t]{0.42\textwidth}
         \centering
         \includegraphics[width=1\textwidth]{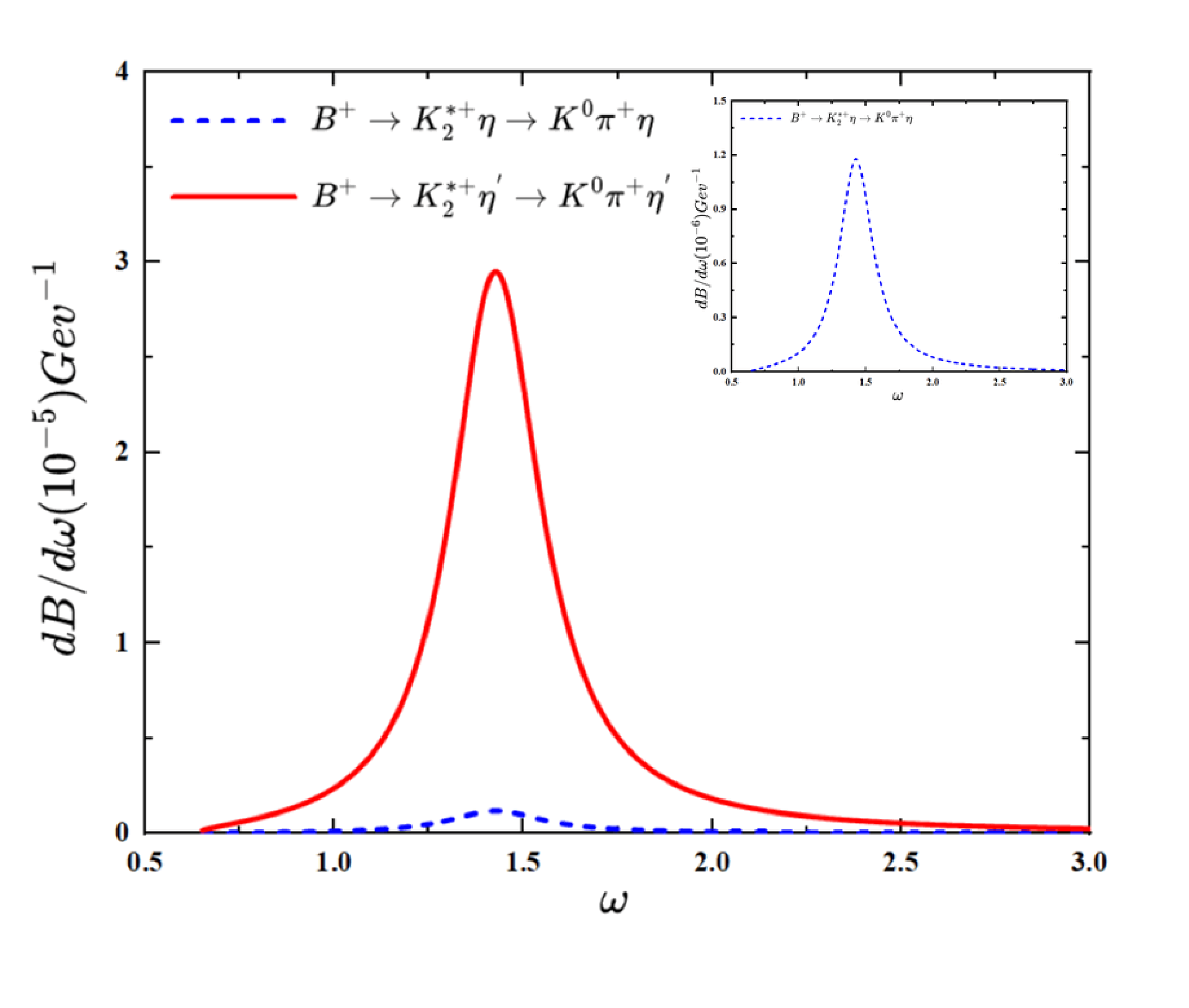}
         \centerline{(b)}
    \end{minipage}
   \caption{ The predicted $B^+\to K^{*0}_2 \pi^+\to K^+ \pi^- \pi^+, B^0\to K^{*+}_2 \pi^-\to K^0 \pi^+ \pi^-$ (a) and $B^+\to K^{*+}_2\eta^{(\prime)}\to K^0\pi^+\eta^{(\prime)}$ (b) decay spectra in the
$K\pi$ invariant mass.}
        \label{diffbranch}
   \end{figure}
The decay amplitudes for the quasi-two-body decays $B\to K^*_2 P\to K\pi P$ depend on the $K\pi$ invariant mass, in contrast to the fixed kinematics in two-body decays. So we can present the differential distribution of the branching ratios shown in Figure \ref{diffbranch}, where we take the decays $B^+\to K^{*0}_2\pi^+\to K^+\pi^-\pi^+, B^0\to K^{*+}_2\pi^-\to K^0\pi^+\pi^-$ and $B^+\to K^{*+}_2\eta^{(\prime)}\to K^0\pi^+\eta^{(\prime)}$ as illustrative examples. One can see that
the differential branching ratios for these considered decays exhibit peaks at the $K^*_2$ meson mass. The main portion of the branching ratios lies
in the region around the pole mass of the $K^*_2$ resonance as expected. Although
 we plot the differential branching ratios versus the invariant mass $\omega$ in the range $m_K+m_\pi$ to $3.0$ GeV, the contributions from
 the region $\omega>2.5$ GeV are nearly negligible. For example, they only account for approximately $1.5\%$ of the total branching ratio for the decay $B^+\to K^{*0}_2\pi^+\to K^+\pi^-\pi^+$. 
 The pronounced interference between the amplitudes of $B\to K^*_2\eta_q$ and $B\to K^*_2\eta_s$ leads to a sizable difference in the peak heights of the differential distributions of the branching ratios for $B^+\to K^{*+}_2\eta\to K^0\pi^+\eta$ and $B^+\to K^{*+}_2\eta^{\prime}\to K^0\pi^+\eta^{\prime}$. Certainly, higher-order corrections may modify this discrepancy.

\begin{figure}[h]
\centering
    \begin{minipage}[t]{0.43\textwidth}
        \centering
        \includegraphics[width=1.1\textwidth]{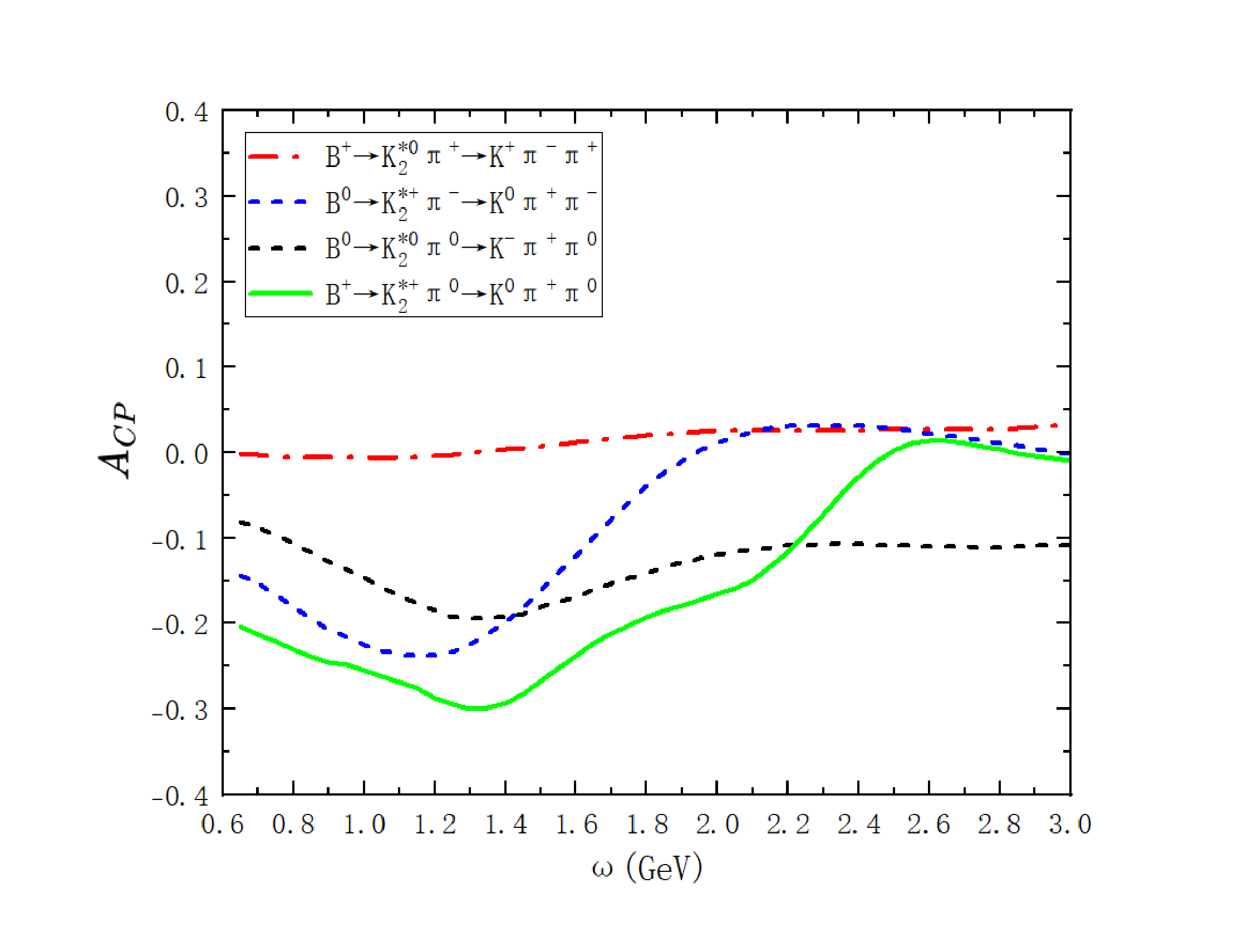}
         \centerline{(a)}
        \end{minipage}
        \begin{minipage}[t]{0.43\textwidth}
        \centering
        \includegraphics[width=1.1\textwidth]{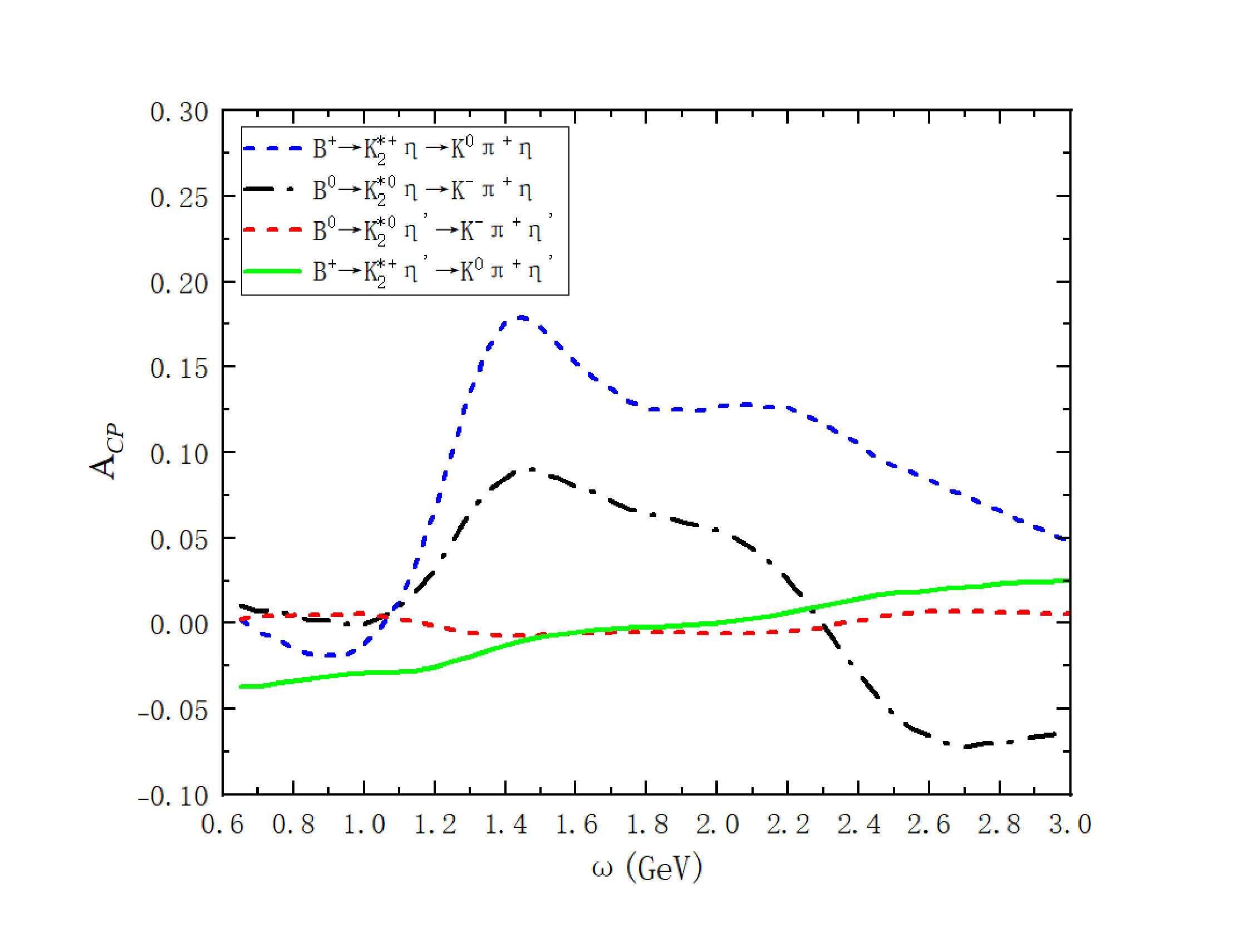}
         \centerline{(b)}
    \end{minipage}
    \caption{ The differential distributions of $A_{CP}(\omega)$ for the decays $B\to K^{*}_2 \pi \to K\pi \pi$ (a) and $B\to K^{*}_2\eta^{(\prime)} \to K\pi\eta^{(\prime)}$ (b).}
        \label{cp}
   \end{figure}

Now we turn to the evaluation of the CP violation for the considered decays.
The direct CP violation induced by the interference between tree and penguin amplitudes can be defined as
\begin{equation}
    A_{CP}=\frac{\Gamma\left(B^-(B^0) \to \bar f \right)-\Gamma\left(B^+(\bar B^0) \to f \right)}{\Gamma\left(B^-(B^0) \to \bar f \right)
    +\Gamma\left(B^+(\bar B^0) \to f \right)},
    \label{cpeq}
\end{equation}
where $\bar f$ is the CP conjugated final state of $f$.  The numerical results for these direct CP asymmetries are listed in Table \ref{cpv},
where the errors are the same as those given in Eqs. (\ref{btok20piz})-(\ref{btok2zpif}). Unlike the branching ratio, the direct
CP asymmetry is not sensitive to the parameters in the DAs, but suffers from large uncertainties originating from the hard scale $t$ and the
QCD scale $\Lambda_{Q C D}$. Such uncertainties can be reduced by including higher-order corrections. Note that the measured CP violation is just a number for two-body $B$ decays, whereas in three-body decays one can measure the CP asymmetry distribution, which is modulated by the finite width of the relevant resonance that enters the timelike form factors. 
\begin{table}[h]
	\caption{Direct CP asymmetries ($\times 10^{-2}$) of the decays
		$B \to K^{*}_2\pi$ and $B\to K^{*}_2\eta^{(\prime)}$. All uncertainties have been added in quadrature. For comparison, we also present the results from the PQCD approach in the two-body framework \cite{Zouzt1} and the QCDF \cite{Cheng2010}, together with the experimental data \cite{pdg24}.  }
	\label{tab:my_label}
	\centering
	\renewcommand\arraystretch{2}
	\begin{tabular}{cccccc}
		\hline\hline
		Decay modes  &  This work      &   Previous PQCD \cite{Zouzt1} &  QCDF \cite{Cheng2010}   &  Expt.\cite{pdg24}\\ \hline
		
		$ B^+ \to K^{*0}_2 \pi^{+}  $   &  $0.45_{-0.25-0.00-1.24}^{+0.19+0.00+1.36} $ &   $-5.5^{+3.1}_{-1.3}$ &  $1.6^{+2.2}_{-1.8}$ & $5\pm23^{+18}_{-8}$\\
		\hline
		$ B^+ \to  K^{*+}_2 \pi^{0}   $   &   $-26.0_{-0.3-0.0-0.5}^{+1.0+0.0+2.3}$ &    $-6.9\pm4.8$    &   $0.2^{+17.8}_{-14.8}$     &  \\ \hline
		$ B^0 \to  K^{*+}_2\pi^{-} $   &   $-17.2_{-0.0-0.0-1.6}^{+0.5+0.0+5.3}$   &   $-17.5_{-2.7}^{+3.4}$    &   $1.7^{+4.2}_{-5.2}$    &  $-29\pm22\pm9$ \\ \hline
		$ B^0 \to  K^{*0}_2\pi^{0} $   &   $-17.9_{-1.7-0.0-1.2}^{+1.5+0.0+1.0}$   &  $-10.7\pm2.6$    &   $7.1^{+23.5}_{-24.1}$    &   \\ \hline\hline
		$ B^+ \to  K^{*+}_2\eta $   &   $15.3_{-0.9-0.0-1.4}^{+0.0+0.0+0.7}$  & $-5.4^{+3.4}_{-2.5}$ &  $1.5_{-5.6}^{+7.4}$    &   $-45\pm30\pm2$    &   \\ \hline
		$ B^+ \to  K^{*+}_2\eta^\prime $   &   $-0.78_{-0.18-0.00-0.04}^{+0.13+0.00+0.13}$  & $2.0^{+0.9}_{-0.6}$ &  $-1.7_{-3.9}^{+3.2}$    &   $15\pm13\pm2$    &   \\ \hline
		$ B^0 \to  K^{*0}_2\eta $   &   $7.7_{-0.4-0.0-0.5}^{+0.1+0.0+0.2}$  & $-5.0\pm1.8$ &  $3.2_{-4.8}^{+16.5}$    &   $-7\pm19\pm2$    &   \\ \hline
		$ B^0 \to  K^{*0}_2\eta^\prime $   &   $-0.63_{-0.14-0.00-0.00}^{+0.12+0.00+0.02}$  & $0.7^{+0.3}_{-0.2}$ & -2.2$_{-4.0}^{+3.3}$    &   $14\pm18\pm2$    &   \\  \hline\hline
	\end{tabular}
	\label{cpv}
\end{table}
From the numerical results, we find the following points:
\begin{enumerate}
\item 
Our prediction $A_{CP}(B^0\to K^{*+}_2\pi^-)=(-17.2^{+5.3}_{-1.6})\%$ is consistent with the earlier PQCD result $(-17.5^{+3.4}_{-2.7})\%$ obtained
within the two-body framework, as well as the experimental measurement $(-29\pm24)\%$, which suffers from large statistical uncertainties. The direct CP asymmetry 
 $A_{CP}(B^+ \to K^{*0}_2 \pi^{+})=(0.45^{+1.37}_{-1.26})\%$ has an opposite sign compared with the earlier PQCD result $(-5.5^{+3.1}_{-1.3})\%$, but its sign is consistent with the QCDF calculation $(1.6^{+2.2}_{-1.8})\%$. Combining the PDG data $(5^{+29}_{-24})\%$ and the latest LHCb measurement $(-8.4\pm19.2)\%$, the CP asymmetry for the decay $B^+ \to K^{*0}_2 \pi^{+}$ differs from zero by only $0.24\sigma$. 
\item 
As we know, the CKM product $V_{tb}V^*_{ts}$ is almost 50 times larger than $V_{ub}V^*_{us}$. Therefore, for these decays induced by the $b\to s$ transition, the contributions from tree operators to the branching ratios are much smaller compared to those from penguin operators. For example, the tree operator contributions to the branching ratios for the decays $B^{0} \to K^{* 0}_2\pi^{0}$ and $B^{+} \to K^{*+}_2\pi^{0}$ can reach about $8\%$, while those for $B^{+} \to K^{* 0}_2\pi^{+}$ and $B^{0} \to K^{*+}_2\pi^{-}$ are far smaller and can be almost neglected. Even though the amplitudes of tree operators contribute only modestly to the branching ratios, the strong phases they generate can have a sizable impact on the CP asymmetries.    
\item
 Compared with the two-body framework, the most significant difference concerns the treatment of $K^*_2$. We employ the $D$-wave $K\pi$ two-meson DAs, whose normalization coefficient, namely the timelike form factor $F_{K\pi}(\omega)$, is parameterized by the relativistic Breit-Wigner formula and introduces an additional complex phase. 
The strong phases of the decays $B\to K^*_2\eta^{(\prime)}\to K\pi \eta^{(\prime)}$ calculated in this work differ markedly from those derived within the two-body framework \cite{Zouzt1}, leading to opposite signs for the CP asymmetries. Moreover, the difference in the Gegenbauer moments for the $\eta^{(\prime)}$ LCDAs, compared with those adopted in earlier PQCD calculations, is also one source of the discrepancy in CP violation. 
Nevertheless, both the PQCD and QCDF approaches predict small CP asymmetries in $B^{+(0)}\to K^{*+(0)}\eta^\prime$, although they have relatively large branching ratios.
% By contrast, the decays $B^{+(0)}\to K^{*+(0)}\eta$ feature larger CP asymmetries with opposite signs. 
Moreover, all available theoretical and experimental studies consistently show opposite signs for the CP asymmetries between the decays $B^{+(0)}\to K^{*+(0)}\eta$ and  $B^{+(0)}\to K^{*+(0)}\eta^\prime$. Given the substantial discrepancy between experimental measurements and theoretical predictions in these direct CP asymmetries, further efforts on both sides are needed to resolve the tension: theoretically, calculations incorporating higher-order corrections are desirable, while experimentally, a further reduction of statistical uncertainties is required.
\end{enumerate}
In Figure \ref{cp}, we present the differential distributions of the direct CP asymmetries for the decays studied in this work. One can see that $A_{CP}(\omega)$ for $B^+\to K^{*0}_2\pi^+\to K^+\pi^-\pi^+$ stays close to zero across the whole $\omega$ range, so its integrated CP asymmetry is naturally small. By contrast, the other three decays $B^0\to K^{*+}_2\pi^-\to K^0\pi^+\pi^-, B^0\to K^{*0}_2\pi^0\to K^-\pi^+\pi^0$ and $B^+\to K^{*+}_2\pi^0\to K^0\pi^+\pi^0$ exhibit sizable negative CP asymmetries over a broad range of $\omega$. As illustrated in Figure \ref{cp}(a), the decay $B^0\to K^{*+}_2\pi^-\to K^0\pi^+\pi^-$ features a sizable negative CP asymmetry throughout the entire $\omega$ region, in agreement with available experimental data.  
In Figure \ref{cp}(b), the $A_{CP}(\omega)$ curves for $B^0\to K^{*0}\eta^\prime\to K^-\pi^+\eta^\prime$ and $B^+\to K^{*+}\eta^\prime\to K^0\pi^+\eta^\prime$ exhibit only small deviations from zero, in sharp contrast to those of $B^0\to K^{*0}\eta\to K^-\pi^+\eta$ and $B^+\to K^{*+}\eta\to K^0\pi^+\eta$.

{\centering\section{SUMMARY}}

In this paper, we investigate the quasi-two-body decays
$B \to \ K^{*}_2 P \to  K\pi P $ with $P=\pi, \eta^{(\prime)}$ by using the PQCD approach. Under the quasi-two-body decay picture, we adopt the $K \pi$ pair DAs $\Phi^{\text{D-wave}}_{K\pi}$, which include final-state interactions of the $K \pi$ system in the resonance region. The timelike form factor $F_{K \pi}(\omega)$ accounts for both resonant and nonresonant contributions and is parameterized via the relativistic Breit-Wigner line shape for the $\mathrm{D}$-wave resonance $K^*_2$. Using the narrow-width approximation together with isospin conservation, the branching ratios of the two-body decays $B \to K^{*}_2 P$ can be related to those of the quasi-two-body decays $B \to \ K^{*}_2 P \to  K\pi P$. We find that the predicted
branching ratios of the decays $B\to K^*_2\pi$ are consistent with those calculated under the two-body framework within errors. It supports the PQCD approach to exclusive hadronic $B$ meson decays. Certain discrepancies with the available experimental data remain for the decays $B^+\to K^{*0}_2\pi^+$ and $B^0\to K^{*+}_2\pi^-$, and a similar situation holds for the decays $B^{0,+}\to K^{*0,+}_2\eta$. In addition to enhancing the precision of the $D$-wave $K\pi$ two-meson DAs for the tensor resonance $K^*_2$, higher-order corrections may also play an important role in alleviating the tension between theory and experiment. Owing to constructive interference between the amplitudes from $B\to K^*_2\eta_q$ and $B\to K^*_2\eta_s$, the decays
$B^{0,+}\to K^{*0,+}_2\eta^\prime$ yield large branching ratios, which can explain the measured data for $B^+\to K^{*+}_2\eta^{\prime}$, while a discrepancy of a factor of two remains for $B^0\to K^{*0}_2\eta^{\prime}$. Discrepancies among various theoretical treatments of the  origins of the strong phases for these decays are one of the main causes of the divergent predictions about CP asymmetries. Within the PQCD approach, one can obtain a sizable negative CP asymmetry for $B^0\to K^{*+}_2\pi^-$, which is consistent with experimental data within uncertainties. Both theory and experiment favor that the CP asymmetries for $B^{0,+}\to K^{*0,+}_2\eta$ and $B^{0,+}\to K^{*0,+}_2\eta^{\prime}$ have opposite signs. However, the CP asymmetries for individual decays differ substantially among these results, calling for future dedicated studies to resolve the discrepancies.

\section*{Acknowledgment}
We would like to ackowledge Ya Li for helpful discussions. This work is supported by the National Natural Science Foundation of China under
Grant No. 11347030 and the Natural Science Foundation of Henan Province under Grants
No. 232300420116 and No. 252300421302.

\appendix
\section{Decay amplitudes}
The notations LL, LR, SP stand for the contributions arising from the $(V-A)(V-A),(V-A)(V+A)$ and $(S-P)(S+P)$ operators, respectively. 
The amplitudes from the factorizable emission diagrams in Figures 1(a) and 1(b) are given as
\be
\mathcal{F}_{eK^*_2}^{L L}&=& 8 \pi  F_{K \pi}m_{B}^4 C_F \int_0^1 d x_B d z \int_0^{\infty} b_1 b d b_1 d b \phi_B\left(x_B, b_1\right)(1-\eta) \non
&&\times\left\{ \left[\sqrt{\eta}(1-2z)(\phi_s(z)+\phi_t(z))+(1+z)\phi_0(z)\right]\right.\non
&&\left.\times\alpha_s (t_a) h\left(\alpha_a, \beta_a, b_1, b_3\right)  \exp \left[-S_{a b}\left(t_a\right)\right]S_t(z)\right. \non
&&\left.+[2\phi_s(z)-\sqrt{\eta}\phi_0(z)]\alpha_s (t_b) h\left(\alpha_b, \beta_b, b_3, b_1\right)  \exp \left[-S_{a b}\left(t_b\right)\right]S_t(x_B)\right\},\\
\mathcal{F}_{eK^*_2}^{LL}&=& -\mathcal{F}_{eK^*_2}^{LR},\\
\mathcal{F}_{eK^*_2}^{SP}&=& 16 \pi  F_{K \pi}m_{B}^4 C_F \int_0^1 d x_B d z \int_0^{\infty} b_1 b d b_1 d b \phi_B\left(x_B, b_1\right)r_{P} \non
&&\times\left\{ \left[(\eta(2z-1)-1)\phi_0(z)+\sqrt{\eta}z(\phi_t(z)-\phi_s(z))-2\sqrt{\eta}\phi_s(z)\right]\right.\non
&&\left.\times\alpha_s (t_a) h\left(\alpha_a, \beta_a, b_1, b_3\right)  \exp \left[-S_{a b}\left(t_a\right)\right]S_t(z)\right. \non
&&\left.-[(\eta(x_B-2)+x_B)\phi_0(z)+2\sqrt{\eta}(1+\eta-2x_B)\phi_s(z)]\right. \non && \left.\times\alpha_s (t_b) h\left(\alpha_b, \beta_b, b_3, b_1\right)  \exp \left[-S_{a b}\left(t_b\right)\right]S_t(x_B)\right\},
\en
where the mass ratios $r_b=m_b/m_{B}$ and $r_{P}=m^{P}_0/m_B$. 
The amplitudes for the nonfactorizable emission diagrams in Figures 1(c) and 1(d) are written as
\be
\mathcal{M}_{eK^*_2}^{L L}&= & -16 \sqrt{\frac{2}{3}} \pi m_{B}^4 C_F \int_0^1 d x_B d z d x_3 \int_0^{\infty} b_1 b_3 d b_1 d b_3 \phi_B\left(x_B, b_1\right) \phi^A_{P}\left(x_3\right) (1-\eta)\non
&&\times\left\{[(\eta+x_B+x_3-1+\eta(x_B-z-x_3))\phi_0(z)-\sqrt{\eta}(x_B-z)(\phi_s(z)-\phi_t(z))]\right.\non
&&\left.\times\alpha_s (t_c)h\left(\beta_c, \alpha_c,  b_1, b_3\right)  \exp \left[-S_{c d}\left(t_c\right)\right] \right.\non
&&\left. -\left[(2x_B-z-(1-\eta)x_3)\phi_0(x_3)+\sqrt{\eta}(z-x_B)(\phi_s(z)+\phi_t(z))\right]\right.\non
&&\left.\times\alpha_s (t_d)h\left(\beta_d, \alpha_d, b_1, b_3\right)  \exp \left[-S_{c d}(t_d)\right]\right\}, \\
\mathcal{M}_{eK^*_2}^{L R}&= & 16 \sqrt{\frac{2}{3}} \pi m_{B}^4 C_F r_P \int_0^1 d x_B d z d x_3 \int_0^{\infty} b_1 b_3 d b_1 d b_3  \phi_B\left(x_B, b_1\right) \left\{\left[(x_B-(1-\eta)(1-x_3)) \right.\right.\non
&&\left.\left.\times\phi_0(z)(\phi^P_P(x_3)+\phi^T_P(x_3))+\eta(x_B-z)\phi_0(z)(\phi_P^P(x_3)-\phi_P^T(x_3))\right.\right.\non &&\left.\left.+\sqrt{\eta}(z+(1-\eta)(1-x_3))(\phi^t(z)-\phi^s(z))(\phi^P_P(x_3)+\phi^T_P(x_3))\right]\right.\non
&&\left.\times\alpha_s (t_c)  h\left(\beta_c, \alpha_e, b_1, b_3\right)  \exp \left[-S_{c d}\left(t_c\right)\right]+\alpha_s (t_d)  h\left(\beta_d, \alpha_d, b_1, b_3\right)  \exp \left[-S_{c d}\left(t_d\right)\right]\right. \non
&&\left.\times\left[\phi^0(z)(\eta(x_B-z)(\phi^P_P(x_3)+\phi^T_P(x_3))+(x_B+(\eta-1)x_3)(\phi^P_P(x_3)-\phi^T_P(x_3)))\right.\right.\non &&\left.\left.+\sqrt{\eta}(2x_B(\phi^P_3(x_3)\phi^s_2(z)+\phi^T_3(x_3)\phi^t(z))-z(\phi^P_P(x_3)+\phi^T_P(x_3))(\phi^s(z)+\phi^t(z))\right.\right.\non &&\left.\left.+(\eta-1)x_3(\phi^P_P(x_3)-\phi^T_P(x_3))(\phi^s(z)-\phi^t(z)))
\right]\right\}, \\
\mathcal{M}_{eK^*_2}^{SP}&= & 16 \sqrt{\frac{2}{3}} \pi m_{B}^4 C_F \int_0^1 d x_B d z d x_3 \int_0^{\infty} b_1 b_3 d b_1 d b_3 \phi_B\left(x_B, b_1\right) \phi_P^A(x_3)(\eta-1)\non
&&\times\left\{\left[(z-2x_B+(1-\eta)(1-x_3))\phi^0(z)+\sqrt{\eta}(x_B-z)(\phi^s(z)+\phi^t(z))\right]\right.\non
&&\left.\times\alpha_s (t_c)h\left(\beta_c, \alpha_d, b_1, b_3\right)  \exp \left[-S_{c d}\left(t_c\right)\right]\right. \non
&& \left.+\left[(\eta(x_B-z+x_3)+x_B-x_3)\phi^0(z)+\sqrt{\eta}(x_B-z)(\phi^t(z)-\phi^s(z))\right]\right.\non
&&\left.\times\alpha_s (t_d)h\left(\beta_d, \alpha_d, b_1, b_3\right)  \exp \left[-S_{c d}\left(t_d\right)\right]\right\}.
\en
Note that the integration over $b_3$ has been performed using the $\delta$ function $\delta(b_1-b)$, leaving only integrations over $b_1$ and $b_3$.
The amplitudes from the nonfactorizable and factorizable annihilation diagrams as shown in Figures 1 (e), (f) and (g), (h) are listed as
\be
\mathcal{M}_{aK^*_2}^{L L}&= & 16 \sqrt{\frac{2}{3}} \pi m_{B}^4 C_F \int_0^1 d x_B d z d x_3 \int_0^{\infty} b_1 b_3 d b_1 d b_3 \phi_B\left(x_B, b_1\right)\non
&&\times\left\{\left[(\eta-1)(\eta(1+x_B-z-x_3)+x_B+x_3)\phi^0(z)\phi^A_P(x_3)+\sqrt{\eta}r_P((2x_B-z-(1-\eta)(1-x_3))\right.\right.\non
&&\left.\left.\times(\phi^s(z)\phi^P_P(x_3)-\phi^t(z)\phi^T_P(x_3))+4\phi^s(z)\phi^P_P(x_3)+(z-(1-\eta)(1-x_3))(\phi^s(z)\phi^T_P(x_3)\right.\right.\non && \left.\left.-\phi^t(z)\phi^P_P(x_3)))\right]\alpha_s (t_{e})h\left(\beta_{e}, \alpha_{e},  b_1, b_3\right)  \exp \left[-S_{ef}\left(t_{e}\right)\right] \right.\non
&&\left. +\left[(\eta^2-1)(x_B+z-1) \phi^0(z)\phi^A_P(x_3)+r_P\sqrt{\eta}((2x_B+z+(1-\eta)(1-x_3)-2)
\right.\right.\non &&\left.\left.\times(\phi^s(z)\phi^P_P(x_3)-\phi^t(z)\phi^T_P(x_3))+(z-(1-\eta)(1-x_3))(\phi^s(z)\phi^T_P(x_3)\right.\right.\non &&\left.\left.+\phi^t(z)\phi^P_P(x_3)))\right]\alpha_s (t_f)h\left(\beta_{f}, \alpha_{f}, b_1, b_3\right)  \exp \left[-S_{ef}(t_{f})\right]\right\}, \\
\mathcal{M}_{aK^*_2}^{L R}&= & -16 \sqrt{\frac{2}{3}} \pi m_{B}^4 C_F \int_0^1 d x_B d z d x_3 \int_0^{\infty} b_1 b_3 d b_1 d b_3 \phi_B\left(x_B, b_1\right)\non
&&\times\left\{\left[(\eta-1)\sqrt{\eta}(x_B-z-1)\phi^A_P(x_3)(\phi^s(z)-\phi^t(z))-r_P\phi^0(z)((\eta(x_B-z-x_3)\right.\right.\non
&&\left.\left.+x_B+x_3-2)\phi^P_P(x_3)+((1-\eta)(x_B+x_3-2)+\eta z)\phi^T_P(x_3))\right]\right.\non && \left.\times\alpha_s (t_{e})h\left(\beta_{e}, \alpha_{e},  b_1, b_3\right)  \exp \left[-S_{ef}\left(t_{e}\right)\right] \right.\non
&&\left. +\left[(\eta-1)\sqrt{\eta}(x_B+z-1)\phi^A_P(x_3)(\phi^s(z)-\phi^t(z))+r_P\phi^0(z)((\eta(x_B+z-x_3)
\right.\right.\non &&\left.\left.-x_B+x_3)\phi^T_P(x_3)-(\eta(x_B+z+x_3-2)+x_B-x_3)\phi^P_P(x_3))\right]\right.\non&&\left.
\times\alpha_s (t_{f})h\left(\beta_{f}, \alpha_{f}, b_1, b_3\right)  \exp \left[-S_{ef}(t_{f})\right]\right\},\\
\en
\be
\mathcal{F}_{aK^*_2}^{L L}&=&-8 \pi f_{B} m_{B}^4 C_F  \int_0^1  d z d x_3 \int_0^{\infty} b b_3 d b d b_3  \left\{\left[(\eta-1)(z-1)\phi^0(z)\phi^A_P(x_3)\right.\right. \non
&& \left.\left.+2\sqrt{\eta}r_P\phi^P_P(x_3)(z(\phi^s(z)-\phi^t(z))-2\phi^s(z))\right]
\alpha_s (t_g) h\left(\alpha_g,\beta_g, b, b_3\right) \exp \left[-S_{gh}\left(t_g\right)\right]S_t(z) \right.\non
&&\left.-\left[(\eta-1)((\eta-1)x_3-\eta)\phi^0(z)\phi^A_P(x_3)+2\sqrt{\eta}r_P\phi^s(z)((1-\eta)(1-x_3)(\phi^P_P(x_3)+\phi^T_P(x_3))\right.\right.\non
&&\left.\left.-2\phi^P_P(x_3))\right]\alpha_s (t_h) h\left(\alpha_h, \beta_h, b_3, b\right)  \exp \left[-S_{gh}\left(t_h\right)\right]S_t(x_3)\right\}, \\
\mathcal{F}_{aK^*_2}^{SP}&=&16 \pi f_{B} m_{B}^4 C_F  \int_0^1  d z d x_3 \int_0^{\infty} b b_3 d b d b_3  \left\{\left[\sqrt{\eta}(1-\eta)(1-z)\phi^A_P(x_3)(\phi^s(z)+\phi^t(z))\right.\right. \non
&& \left.\left.-2r_P(1+\eta(1-z))\phi^0(z)\phi^P_P(x_3)\right]
\alpha_s (t_g) h\left(\alpha_g,\beta_g, b, b_3\right) \exp \left[-S_{gh}\left(t_g\right)\right]S_t(z) \right.\non
&&\left.+\left[2\sqrt{\eta}(1-\eta)\phi^s(z)\phi^A_P(x_3)-r_P\phi^0(z)((1-\eta)x_3(\phi^P_P(x_3)-\phi^T_P(x_3))\right.\right.\non
&&\left.\left.+2\eta\phi^P_P(x_3))\right]\alpha_s (t_h) h\left(\alpha_h, \beta_h, b_3, b\right)  \exp \left[-S_{gh}\left(t_h\right)\right]S_t(x_3)\right\}.
\en
The amplitudes from the nonfactorizable emission diagrams in Figures 2($c^\prime$) and 2($d^\prime$) are listed as
\be
\mathcal{M}_{eP}^{L L}&= & 16 \sqrt{\frac{2}{3}} \pi m_{B}^4 C_F \int_0^1 d x_B d z d x_3 \int_0^{\infty} b_1 b d b_1 d b \phi_B\left(x_B, b_1\right) \phi^0(z)\non
&&\times\left\{\left[(\eta^2-1)(x_B+z-1)\phi^A_P(x_3)+r_P(\eta(x_B+z+x_3-2)+x_B-x_3)\phi^P_P(x_3)\right.\right.\non
&&\left.\left.+r_P(\eta(x_B+z-x_3)-x_B+x_3)\phi^T_P(x_3)\right]\alpha_s (t_{c^\prime})h\left(\beta_{c^\prime}, \alpha_{c^\prime},  b_1, b\right)  \exp \left[-S^\prime_{c d}\left(t_{c^\prime}\right)\right] \right.\non
&&\left. -\left[(\eta-1)(2x_B-z-(1-\eta)x_3)\phi^A_P(x_3)+r_P\eta(x_B-z)(\phi^P_P(x_3)-\phi^T_P(x_3))
\right.\right.\non &&\left.\left.+r_P(x_B+(\eta-1)x_3)(\phi^P_P(x_3)
+\phi^T_P(x_3))\right]\alpha_s (t_{d^\prime})h\left(\beta_{d^\prime}, \alpha_{d^\prime}, b_1, b\right)  \exp \left[-S^\prime_{c d}(t_{d^\prime})\right]\right\}, \\
\mathcal{M}_{eP}^{L R}&= & 16 \sqrt{\frac{2}{3}} \pi m_{B}^4 C_F \int_0^1 d x_B d z d x_3 \int_0^{\infty} b_1 b d b_1 d b \phi_B\left(x_B, b_1\right) \phi^0(z)\non
&&\times\left\{\left[(\eta-1)(x_B+z-1)\phi^A_P(x_3)(\phi^s(z)+\phi^t(z))+r_P(\eta(1-x_3)+1-2x_B-z+x_3)\right.\right.\non &&\left.\left. 
\times(\phi^s(z)\phi^P_P(x_3)-\phi^t(z)\phi^T_P(x_3))+r_\pi(\eta(1-x_3)+z+x_3-1)\right.\right.\non
&&\left.\left.\times(\phi^s(z)\phi^T_P(x_3)+\phi^t(z)\phi^P_P(x_3)\right]\alpha_s (t_c)h\left(\beta_{c^\prime}, \alpha_{c^\prime},  b_1, b\right)  \exp \left[-S^\prime_{c d}\left(t_{c^\prime}\right)\right] \right.\non
&&\left. -\left[(\eta-1)(x_B-z)\phi^A_P(x_3)(\phi^s(z)-\phi^t(z))-2x_Br_P(\phi^s(z)\phi^P_P(x_3)+\phi^t(z)\phi^T_P(x_3))
\right.\right.\non &&\left.\left.+r_P z(\phi^P_P(x_3)-\phi^T_P(x_3))(\phi^s(z)-\phi^t(z))+r_P(1-\eta)x_3(\phi^P_P(x_3)+\phi^T_P(x_3))\right.\right. \non && \left.\left.\times(\phi^s(z)+\phi^t(z))\right]\alpha_s (t_{d^\prime})h\left(\beta_{d^\prime}, \alpha_{d^\prime}, b_1, b\right)  \exp \left[-S^\prime_{c d}(t_{d^\prime})\right]\right\}, \\
\mathcal{M}_{eP}^{SP}&= & 16 \sqrt{\frac{2}{3}} \pi m_{B}^4 C_F \int_0^1 d x_B d z d x_3 \int_0^{\infty} b_1 b d b_1 d b \phi_B\left(x_B, b_1\right) \phi^0(z)\non
&&\times\left\{\left[(\eta-1)(2x_B+z+\eta(x_3-1)-x_3-1)\phi^A_P(x_3)+r_P(\eta(x_B+z+x_3-2)\right.\right.\non
&&\left.\left.+x_B-x_3)\phi^P_P(x_3)-r_P(\eta(x_B+z-x_3)-x_B+x_3)\phi^T_P(x_3)\right]\right.\non &&\left.\times\alpha_s (t_{c^\prime})h\left(\beta_{c^\prime},
\alpha_{c^\prime},  b_1, b\right)  \exp \left[-S^\prime_{c d}\left(t_{c^\prime}\right)\right] -\alpha_s (t_{d^\prime})h\left(\beta_{d^\prime}, \alpha_{d^\prime}, b_1, b\right)  \exp \left[-S^\prime_{c d}(t_{d^\prime})\right]\right.\non
&&\left. \times\left[(\eta^2-1)(x_B-z)\phi^A_P(x_3)+r_P(\eta(x_B-z+x_3)+x_B-x_3)\phi^P_P(x_3)
\right.\right.\non &&\left.\left.+r_P(\eta(x_B-z-x_3)-x_B+x_3)\phi^T_P(x_3)\right]\right\}.
\en
The amplitudes for the nonfactorizable and factorizable annihilation diagrams as shown in Figures 2($e^\prime$), 2($f^\prime$) and 2($g^{\prime}$), 2($h^\prime$) are given as
\be
\mathcal{M}_{aP}^{L L}&= & 16 \sqrt{\frac{2}{3}} \pi m_{B}^4 C_F \int_0^1 d x_B d z d x_3 \int_0^{\infty} b_1 b_3 d b_1 d b_3 \phi_B\left(x_B, b_1\right)\non
&&\times\left\{\left[(\eta-1)(\eta(x_B+z-1)+x_B+z)\phi^0(z)\phi^A_P(x_3)+\sqrt{\eta}r_P(\eta(1-x_3)-2x_B-z+x_3+1)\right.\right.\non
&&\left.\left.\times(\phi^s(z)\phi^P_P(x_3)-\phi^t(z)\phi^T_P(x_3))+\sqrt{\eta}r_P(\eta(1-x_3)+z+x_3-1)(\phi^s(z)\phi^T_P(x_3)\right.\right.\non && \left.\left.-\phi^t(z)\phi^P(x_3))\right]\alpha_s (t_{e^\prime})h\left(\beta_{e^\prime}, \alpha_{e^\prime},  b_1, b_3\right)  \exp \left[-S_{ef}\left(t_{e^\prime}\right)\right] \right.\non
&&\left. +\left[(\eta-1)(\eta(1+x_B-z-x_3)+x_B+x_3-1) \phi^0(z)\phi^A_P(x_3)+r_P\sqrt{\eta}(z-2x_B+(1-\eta)(1-x_3))
\right.\right.\non &&\left.\left.\times(\phi^s(z)\phi^P_P(x_3)-\phi^t(z)\phi^T_P(x_3))+r_P\sqrt{\eta}(z-(1-\eta)(1-x_3))(\phi^s(z)\phi^T_P(x_3)\right.\right.\non &&\left.\left.-\phi^t(z)\phi^P_P(x_3))\right]\alpha_s (t_{f^\prime})h\left(\beta_{f^\prime}, \alpha_{f^\prime}, b_1, b_3\right)  \exp \left[-S_{ef}(t_{f^\prime})\right]\right\}, \\
\mathcal{M}_{aP}^{L R}&= & 16 \sqrt{\frac{2}{3}} \pi m_{B}^4 C_F \int_0^1 d x_B d z d x_3 \int_0^{\infty} b_1 b_3 d b_1 d b_3 \phi_B\left(x_B, b_1\right)\non
&&\times\left\{\left[(\eta-1)\sqrt{\eta}(x_B+z-2)\phi^A_P(x_3)(\phi^s(z)+\phi^t(z))+r_P\phi^0(z)((\eta(x_B+z+x_3-3)\right.\right.\non
&&\left.\left.+x_B-x_3-1)\phi^P_P(x_3)+(\eta(x_B+z-x_3-1)-x_B+x_3+1)\phi^T_P(x_3))\right]\right.\non && \left.\times\alpha_s (t_{e^\prime})h\left(\beta_{e^\prime}, \alpha_{e^\prime},  b_1, b_3\right)  \exp \left[-S_{ef}\left(t_{e^\prime}\right)\right] \right.\non
&&\left. +\left[(\eta-1)\sqrt{\eta}(x_B-z)\phi^A_P(x_3)(\phi^s(z)+\phi^t(z))+r_P\phi^0(z)((\eta(1+x_B-z-x_3)
\right.\right.\non &&\left.\left.+x_B+x_3-1)\phi^P_P(x_3)+(\eta(x_B-z+x_3-1)-x_B-x_3+1)\phi^T_P(x_3))\right]\right.\non&&\left.
\times\alpha_s (t_{f^\prime})h\left(\beta_{f^\prime}, \alpha_{f^\prime}, b_1, b_3\right)  \exp \left[-S_{ef}(t_{f^\prime})\right]\right\}, \\
\mathcal{F}_{aP}^{L L}&=&8 \pi f_{B} m_{B}^4 C_F  \int_0^1  d z d x_3 \int_0^{\infty} b b_3 d b d b_3  \left\{\left[(\eta-1)((\eta-1)x_3+1)\phi^0(z)\phi^A(x_3)\right.\right. \non
&& \left.\left.-2\sqrt{\eta}r_\pi\phi^s(z)((\eta-1)x_3(\phi^P_P(x_3)-\phi^T_P(x_3))+2\phi^P_P(x_3))\right]
\right.\non &&\left.\alpha_s (t_{g^\prime}) h\left(\alpha_{g^\prime},\beta_{g^\prime}, b_3, b\right) \exp \left[-S_{gh}\left(t_{g^\prime}\right)\right]S_t(x_3) \right.\non
&&\left.-\left[(\eta-1)z\phi^0(z)\phi^A_P(x_3)+2\sqrt{\eta}r_\pi\phi^P_P(x_3)((\eta-z-1)\phi^s(z)\right.\right.\non
&&\left.\left.+(1-z-\eta)\phi^t(z))\right]\alpha_s (t_{h^\prime}) h\left(\alpha_{h^\prime}, \beta_{h^\prime}, b, b_3\right)  \exp \left[-S_{gh}\left(t_{h^\prime}\right)\right]S_t(z)\right\} ,\\
\mathcal{F}_{aP}^{SP}&= & -16 \pi f_{B} m_{B}^4 C_F  \int_0^1  d z d x_3 \int_0^{\infty} b b_3 d b d b_3    \non
&&\times\left\{[2\sqrt{\eta}(\eta-1)\phi^A_P(x_3)\phi^s(z)-r_P\phi^0(z)((1+\eta+(\eta-1)x_3)\phi^P_P(x_3)\right.\non && \left.+(\eta-1)(x_3-1)\phi^T_P(x_3))]\alpha_s (t_{g^\prime})  h(\alpha_{g^\prime}, \beta_{g^\prime}, b_3, b)  \exp \left[-S_{gh}\left(t_{g^\prime}\right)\right]S_t(x_3) \right.\non
&& \left.+[\sqrt{\eta}(\eta-1)z\phi^A_P(x_3)(\phi^s(z)-\phi^t(z))+2r_P(\eta(1-z)-1)\phi^0(z)\phi^P_P(x_3)]\right.\non
&&\left.\times\alpha_s (t_{h^\prime}) h(\alpha_{h^\prime},\beta_{h^\prime}, b, b_3)  \exp \left[-S_{gh}\left(t_{h^\prime}\right)\right]S_t(z)\right\}.
\en

The explicit expressions of the hard functions $h(\alpha, \beta, b_1, b_2) $ are obtained from the Fourier transform of the hard kernels and given as
\begin{equation}
	\begin{aligned}
		h\left(\alpha, \beta, b_1, b_2\right) & =h_1\left(\beta, b_2\right) \times h_2\left(\alpha, b_1, b_2\right), \\
		h_1\left(\beta, b_2\right) & = \begin{cases}K_0\left(\sqrt{\beta} b_2\right), & \beta>0 ;\\
			K_0\left(i \sqrt{-\beta} b_2\right), & \beta<0,\end{cases} \\
		h_2\left(\alpha, b_1, b_2\right) & = \begin{cases}\theta\left(b_2-b_1\right) I_0\left(\sqrt{\alpha} b_1\right) K_0\left(\sqrt{\alpha} b_2\right)+\left(b_1 \leftrightarrow b_2\right), & \alpha>0 ; \\
			\theta\left(b_2-b_1\right) I_0\left(\sqrt{-\alpha} b_1\right) K_0\left(i \sqrt{-\alpha} b_2\right)+\left(b_1 \leftrightarrow b_2\right), & \alpha<0 ,\end{cases}
	\end{aligned}
\end{equation}
where $K_0$ and $I_0$ are modified Bessel functions with $K(ix)=\frac{\pi}{2}(-N_0(x)+iJ_0(x))$ and $J_0$ is the Bessel function.
The hard scales $t_i$ are chosen as the maximum of the virtuality of the internal momentum transition in the hard amplitudes and listed as follows
\begin{equation}
	\begin{aligned}
		t_a & =\max \left\{m_{B} \sqrt{\left|\alpha_a\right|}, m_{B} \sqrt{\left|\beta_a\right|}, 1 / b_1, 1 / b_3\right\}, && t_b=\max \left\{m_{B} \sqrt{\left|\alpha_b\right|}, m_{B} \sqrt{\left|\beta_b\right|}, 1 / b_1, 1 / b_3\right\}, \\
		t_c & =\max \left\{m_{B} \sqrt{\left|\alpha_c\right|}, m_{B} \sqrt{\left|\beta_c\right|}, 1 / b_1, 1 / b\right\}, && t_d=\max \left\{m_{B} \sqrt{\left|\alpha_d\right|}, m_{B} \sqrt{\left|\beta_d\right|}, 1 / b_1, 1 / b\right\}, \\
t_{c^\prime} & =\max \left\{m_{B} \sqrt{\left|\alpha_{c^\prime}\right|}, m_{B} \sqrt{\left|\beta_{c^\prime}\right|}, 1 / b_1, 1 / b\right\}, && t_{d^\prime}=\max \left\{m_{B} \sqrt{\left|\alpha_{d^\prime}\right|}, m_{B} \sqrt{\left|\beta_{d^\prime}\right|}, 1 / b_1, 1 / b\right\}, \\		
		t_{e^\prime} & =\max \left\{m_{B}\sqrt{\left|\alpha_{e^\prime}\right|}, m_{B} \sqrt{\left|\beta_{e^\prime}\right|}, 1 / b_3, 1 / b_1\right\}, && t_{f^\prime}=\max \left\{m_{B} \sqrt{\left|\alpha_{f^\prime}\right|}, m_{B} \sqrt{\left|\beta_{f^\prime}\right|}, 1 / b_3, 1 / b_1\right\},\\
		t_{g^\prime} & =\max \left\{m_{B} \sqrt{\left|\alpha_{g^\prime}\right|}, m_B \sqrt{\left|\beta_{g^\prime}\right|}, 1 / b_3, 1 / b\right\}, && t_{h^\prime}=\max \left\{m_{B} \sqrt{\left|\alpha_{h^\prime}\right|}, m_{B} \sqrt{\left|\beta_{h^\prime}\right|}, 1 / b, 1 / b_3\right\},
	\end{aligned}
\end{equation}
where
\begin{equation}
	\begin{aligned}
		& \alpha_a=r_b^2+z-1, &&\beta_a=x_Bz , \\
		& \alpha_b=x_B-\eta, &&\beta_b=\beta_a, \\
		& \alpha_c=\beta_a, &&\beta_c=-z((1-x_3)(1-\eta)-x_B) , \\
		& \alpha_d=\beta_a, &&\beta_d=-z(x_3(1-\eta)-x_B), \\
		& \alpha_{e}=-(1-z)(\eta+x_3(1-\eta)), &&\beta_{e}=r_b^2-(z-x_B)((1-\eta)(1-x_3)-x_B), \\
& \alpha_{f}=\alpha_{e}, &&\beta_{f}=(1-x_B-z)(x_B-x_3(1-\eta)-\eta), \\
& \alpha_{g}=z-1, &&\beta_{g}=\alpha_{e}, \\
& \alpha_{h}=-\eta-(1-\eta)x_3, &&\beta_{h}=\alpha_{e} ;\\		
		& \alpha_{c^\prime}=x_B(1-\eta)x_3, &&\beta_{c^\prime}=(x_B+z-1)(\eta+x_3(1-\eta)) , \\
        & \alpha_{d^\prime}=\alpha_{c^\prime}, &&\beta_{d^\prime}=(x_B-z)x_3(1-\eta), \\		
		& \alpha_{e^\prime}=-z(1-x_3)(1-\eta), &&\beta_{e^\prime}=r_b^2-(1-z-x_B)(\eta-x_B+(1-\eta)x_3), \\
		& \alpha_{f^\prime}=\alpha_{e^\prime}, &&\beta_{f^\prime}=(x_B-z)((1-\eta)(1-x_3)-x_B), \\
		& \alpha_{g^\prime}=(1-\eta)x_3-1, &&\beta_{g^\prime}=\alpha_{e^\prime}, \\
		& \alpha_{h^\prime}=-z(1-\eta), &&\beta_{h^\prime}=\alpha_{e^\prime} .\\
	\end{aligned}
\end{equation}
The Sudakov factors can be written as
\begin{equation}
	\begin{aligned}
		S_{a b}(t)= & s\left(\frac{m_{B}}{\sqrt{2}} x_B, b_1\right)+s\left(\frac{m_{B}}{\sqrt{2}} x_3, b_3\right)+s\left(\frac{m_{B}}{\sqrt{2}} (1-x_3), b_3\right)+\frac{5}{3} \int_{1 / b_1}^t \frac{d \bar \mu}{\bar\mu}\gamma_q(\alpha_s(\bar\mu))+2 \int_{1 / b_3}^t \frac{d \bar\mu}{\bar\mu} \gamma_q(\alpha_s(\bar\mu)), \\
		S_{c d}(t)= & s\left(\frac{m_{B}}{\sqrt{2}} x_B, b_1\right)+s\left(\frac{m_{B}}{\sqrt{2}} z, b_1\right)+s\left(\frac{m_{B}}{\sqrt{2}} (1-z), b_1\right)+s\left(\frac{m_{B}}{\sqrt{2}} x_3, b_3\right)+s\left(\frac{m_{B}}{\sqrt{2}} (1-x_3), b_3\right) \\
		& +\frac{11}{3} \int_{1 / b_1}^t \frac{d \bar\mu}{\bar\mu} \gamma_q(\alpha_s(\bar\mu))+2 \int_{1 / b_3}^t \frac{d \bar\mu}{\bar\mu} \gamma_q(\alpha_s(\bar\mu)), \\
S^\prime_{c d}(t)= & s\left(\frac{m_{B}}{\sqrt{2}} x_B, b_1\right)+s\left(\frac{m_{B}}{\sqrt{2}} z, b\right)+s\left(\frac{m_{B}}{\sqrt{2}} (1-z), b\right)+s\left(\frac{m_{B}}{\sqrt{2}} x_3, b_1\right)+s\left(\frac{m_{B}}{\sqrt{2}} (1-x_3), b_1\right) \\		
		& +\frac{11}{3} \int_{1 / b_1}^t \frac{d \bar\mu}{\bar\mu} \gamma_q(\alpha_s(\bar\mu))+2 \int_{1 / b}^t \frac{d \bar\mu}{\bar\mu} \gamma_q(\alpha_s(\bar\mu)), \\
		S_{ef}(t)= & s\left(\frac{m_{B}}{\sqrt{2}} x_B, b_1\right)+s\left(\frac{m_{B}}{\sqrt{2}} z, b_3\right)+s\left(\frac{m_{B}}{\sqrt{2}} (1-z), b_3\right)+s\left(\frac{m_{B}}{\sqrt{2}} x_3, b_3\right)+s\left(\frac{m_{B}}{\sqrt{2}} x_3, b_3\right) \\
		& +\frac{5}{3} \int_{1 / b_1}^t \frac{d \bar\mu}{\bar\mu} \gamma_q(\alpha_s(\bar\mu))+4 \int_{1 / b_3}^t \frac{d \bar\mu}{\bar\mu} \gamma_q(\alpha_s(\bar\mu)),\\
		S_{gh}(t)= & s\left(\frac{m_{B}}{\sqrt{2}} z, b\right)+s\left(\frac{m_{B}}{\sqrt{2}} (1-z), b\right)+s\left(\frac{m_{B}}{\sqrt{2}} x_3, b_3\right)+s\left(\frac{m_{B}}{\sqrt{2}} (1-x_3), b_3\right) \\
		& +2 \int_{1 / b}^t \frac{d \bar\mu}{\bar\mu} \gamma_q(\alpha_s(\bar\mu))+2 \int_{1 / b_3}^t \frac{d \bar\mu}{\bar\mu} \gamma_q(\alpha_s(\bar\mu)).
	\end{aligned}
\end{equation}
As we know, the double logarithms $\alpha_sln^2x$ produced by the radiative corrections are not
small expansion parameters when the end point region is important. In order to improve the
perturbative expansion, the threshold resummation of these logarithms to all orders is needed, which
leads to a quark jet function
\be
S_t(x)=\frac{2^{1+2c}\Gamma(3/2+c)}{\sqrt{\pi}\Gamma(1+c)}[x(1-x)]^c,
\en
with $c=0.3$. It is effective to smear the end-point singularity as $x\to0$.

By combining the amplitudes from the different Feynman diagrams, the total decay amplitudes for the quasi-two-body decays $B \rightarrow  K^{*}_2 P \rightarrow K \pi P$ are given as
\be
\mathcal{A}\left(B^+ \to K^{*0}_2\pi^+\to K^+\pi^- \pi^+ \right)&= &  V_{u s} V_{u b}^*\left[a_1 \mathcal{F}_{a\pi}^{L L}+C_1 \mathcal{M}_{a\pi}^{L L}\right] - V_{t s} V_{t b}^*\left[(C_3-\frac{1}{2}C_9)\mathcal{M}_{e\pi}^{LL} \right.\non
&& \left.+(C_5-\frac{1}{2}C_7)\mathcal{M}_{e\pi}^{LR}+\left(C_3+C_9\right)\mathcal{M}_{a\pi}^{LL}+(C_5+C_7)
\mathcal{M}_{a\pi}^{LR} \right.\non
&&\left. +\left(a_4+a_{10}\right)\mathcal{F}_{a\pi}^{L L}+\left(a_6+a_8\right)\mathcal{F}_{a\pi}^{SP} \right],\label{k20piz}\\
\mathcal{A}\left(B^+ \to K^{*+}_2\pi^0\to K^0\pi^+ \pi^0 \right)&= &  V_{u s} V_{u b}^*\left[a_2 \mathcal{F}_{eK_2}^{L L}+C_2 \mathcal{M}_{eK_2}^{L L}+C_1 \mathcal{M}_{e\pi}^{L L}+a_1 \mathcal{F}_{a\pi}^{L L}+C_1 \mathcal{M}_{a\pi}^{L L}\right] \non
&& - V_{t s} V_{t b}^*\left[\frac{3}{2}(a_9-a_7)\mathcal{F}_{eK_2}^{L L}+\frac{3}{2}(C_{10}\mathcal{M}_{eK^*_2}^{LL}+C_{8}\mathcal{M}_{eK^*_2}^{SP}) \right.\non
&&\left. +\left(C_3+C_9\right)(\mathcal{M}_{e\pi}^{LL}+\mathcal{M}_{a\pi}^{LL})+(C_5+C_7)(
\mathcal{M}_{e\pi}^{LR}+\mathcal{M}_{a\pi}^{LR})\right.\non &&\left.+\left(a_4+a_{10}\right)\mathcal{F}_{a\pi}^{L L}+\left(a_6+a_8\right)\mathcal{F}_{a\pi}^{SP} \right],\label{k2zpi0}\\
\mathcal{A}\left(B^0 \to K^{*+}_2\pi^-\to K^+\pi^0 \pi^- \right)&= &  V_{u s} V_{u b}^*C_1 \mathcal{M}_{e\pi}^{L L}  - V_{t s} V_{t b}^*\left[(C_3+C_9)\mathcal{M}_{e\pi}^{LL}+(C_5+C_7)\mathcal{M}_{e\pi}^{LR}) \right.\non
&&\left. (C_3-\frac{1}{2}C_9)\mathcal{M}_{a\pi}^{LL}+(C_5-\frac{1}{2}C_7)
\mathcal{M}_{a\pi}^{LR} \right.\non
&&\left. +(a_4-\frac{1}{2}a_{10})\mathcal{F}_{a\pi}^{L L}+(a_6-\frac{1}{2}a_8)\mathcal{F}_{a\pi}^{SP} \right],\\
\mathcal{A}\left(B^0 \to K^{*0}_2\pi^0\to K^+\pi^- \pi^0 \right)&= &  V_{u s} V_{u b}^*\left[a_2 \mathcal{F}_{eK^*_2}^{L L}+C_2 \mathcal{M}_{eK^*_2}^{L L}\right]- V_{t s} V_{t b}^*\left[\frac{3}{2}(a_9-a_7)\mathcal{F}_{eK^*_2}^{L L} \right.\non
&&\left. +\frac{3}{2}(C_{10}\mathcal{M}_{eK^*_2}^{LL}+C_{8}\mathcal{M}_{eK^*_2}^{SP})-(C_3-\frac{1}{2}C_9)(\mathcal{M}_{a\pi}^{LL}+\mathcal{M}_{e\pi}^{LL}) \right.\non
&&\left. -(C_5-\frac{1}{2}C_7)
(\mathcal{M}_{a\pi}^{LR}+\mathcal{M}_{e\pi}^{LR})-(a_4-\frac{1}{2}a_{10})\mathcal{F}_{a\pi}^{L L}-(a_6-\frac{1}{2}a_8)\mathcal{F}_{a\pi}^{SP} \right],\label{k20pi0}\\
\mathcal{A}\left(B^0 \to K^{*0}_2\eta_q\to K^+\pi^- \eta_q \right)&= &  V_{u s} V_{u b}^*\left[a_2 \mathcal{F}_{eK^*_2}^{L L}+C_2 \mathcal{M}_{eK^*_2}^{L L}\right]- V_{t s} V_{t b}^*\left[(2a_3-2a_5-\frac{1}{2}a_7+\frac{1}{2}a_9)\mathcal{F}_{eK^*_2}^{L L} \right.\non
&&\left. +(2C_4+\frac{1}{2}C_{10})\mathcal{M}_{eK^*_2}^{LL}+(2C_6+\frac{1}{2}C_{8})\mathcal{M}_{eK^*_2}^{SP}+(C_3-\frac{1}{2}C_9)(\mathcal{M}_{e\eta_q}^{LL}+\mathcal{M}_{a\eta_q}^{LL}) \right.\non
&&\left. +(C_5-\frac{1}{2}C_7)
(\mathcal{M}_{e\eta_q}^{LR}+\mathcal{M}_{a\eta_q}^{LR})+(a_4-\frac{1}{2}a_{10})\mathcal{F}_{a\eta_q}^{L L}+(a_6-\frac{1}{2}a_8)\mathcal{F}_{a\eta_q}^{SP} \right],\label{k20etaq}\\
\mathcal{A}\left(B^0 \to K^{*0}_2\eta_s\to K^+\pi^- \eta_s \right)&= & - V_{t s} V_{t b}^*\left[(a_3+a_4-a_5+\frac{a_7}{2}-\frac{a_9}{2}-\frac{a_{10}}{2})\mathcal{F}_{eK^*_2}^{L L}+(a_6-\frac{a_8}{2})(\mathcal{F}_{eK^*_2}^{SP}+\mathcal{F}_{aK^*_2}^{SP}) \right.\non
&&\left. +(C_3+C_4-\frac{C_9}{2}-\frac{C_{10}}{2})\mathcal{M}_{eK^*_2}^{LL}+(C_5-\frac{C_7}{2})(\mathcal{M}_{eK^*_2}^{LR}+\mathcal{M}_{aK^*_2}^{LR})\right.\non
&&\left. +(C_6-\frac{C_8}{2})\mathcal{M}_{eK^*_2}^{SP}+(C_3-\frac{C_{9}}{2})\mathcal{M}_{aK^*_2}^{LL}+(a_4-\frac{a_{10}}{2})\mathcal{F}_{aK^*_2}^{L L} \right],\label{k20etas}\\
\mathcal{A}\left(B^+ \to K^{*+}_2\eta_q\to K^0\pi^+ \eta_q \right)&= &  V_{u s} V_{u b}^*\left[a_2 \mathcal{F}_{eK^*_2}^{L L}+C_2 \mathcal{M}_{eK^*_2}^{L L}+C_1(\mathcal{M}_{e\eta_q}^{L L}+\mathcal{M}_{a\eta_q}^{L L})+a_1\mathcal{F}_{a\eta_q}^{L L} \right]\non
&& - V_{t s} V_{t b}^*\left[(2a_3-2a_5-\frac{1}{2}a_7+\frac{1}{2}a_9)\mathcal{F}_{eK^*_2}^{L L} +(2C_4+\frac{1}{2}C_{10})\mathcal{M}_{eK^*_2}^{LL}\right.\non
&&\left.+(2C_6+\frac{1}{2}C_{8})\mathcal{M}_{eK^*_2}^{SP}+(C_3+C_9)(\mathcal{M}_{e\eta_q}^{LL}+\mathcal{M}_{a\eta_q}^{LL})\right.\non &&\left.+(C_5+C_7)
(\mathcal{M}_{e\eta_q}^{LR}+\mathcal{M}_{a\eta_q}^{LR})+(a_4+a_{10})\mathcal{F}_{a\eta_q}^{L L}+(a_6+a_8)\mathcal{F}_{a\eta_q}^{SP} \right],\label{k2zetaq}
\en
\be
\mathcal{A}\left(B^+ \to K^{*+}_2\eta_s\to K^0\pi^+ \eta_s \right)&= &  V_{u s} V_{u b}^*\left[C_1\mathcal{M}_{aK^*_2}^{LL}+a_1\mathcal{F}_{eK^*_2}^{L L}\right]- V_{t s} V_{t b}^*\left[(a_3+a_4-a_5+\frac{a_7}{2}-\frac{a_9}{2}-\frac{a_{10}}{2})\mathcal{F}_{eK^*_2}^{L L}\right.\non
&&\left.  +(a_6-\frac{a_8}{2})\mathcal{F}_{eK^*_2}^{SP}+(C_3+C_4-\frac{C_9}{2}-\frac{C_{10}}{2})\mathcal{M}_{eK^*_2}^{LL}+(C_5-\frac{C_7}{2})\mathcal{M}_{eK^*_2}^{LR}\right.\non
&&\left. +(C_6-\frac{C_8}{2})\mathcal{M}_{eK^*_2}^{SP}+(C_3+C_{9})\mathcal{M}_{aK^*_2}^{LL}+(C_5+C_7)\mathcal{M}_{aK^*_2}^{LR}\right.\non &&\left.+(a_4+a_{10})\mathcal{F}_{aK^*_2}^{L L}+(a_6+a_8)\mathcal{F}_{aK^*_2}^{SP} \right],\label{k2zetas}
\en
where the combinations of the Wilson coefficients are given as $a_1=C_2+C_1 / 3, a_2=C_1+C_2 / 3$ and $a_i=C_i+C_{i\pm1}/3 (i=3\sim10)$. The $\pm$ symbol follows the convention that the upper (lower) sign corresponds to odd (even) $i$.
The decay amplitudes for the physical states are then
\be
\mathcal{A}\left(B^0 \to K^{*0}_2\eta\to K^+\pi^- \eta \right)=\mathcal{A}\left(B^0 \to K^{*0}_2\eta_q\to K^+\pi^- \eta_q \right)\cos\phi-\mathcal{A}\left(B^0 \to K^{*0}_2\eta_s\to K^+\pi^- \eta_s \right)\sin\phi,\\
\mathcal{A}\left(B^0 \to K^{*0}_2\eta^\prime\to K^+\pi^- \eta^\prime \right)=\mathcal{A}\left(B^0 \to K^{*0}_2\eta_q\to K^+\pi^- \eta_q \right)\sin\phi+\mathcal{A}\left(B^0 \to K^{*0}_2\eta_s\to K^+\pi^- \eta_s \right)\cos\phi,\\
\mathcal{A}\left(B^+ \to K^{*+}_2\eta\to K^0\pi^+ \eta \right)=\mathcal{A}\left(B^+ \to K^{*+}_2\eta_q\to K^0\pi^+ \eta_q \right)\cos\phi-\mathcal{A}\left(B^+ \to K^{*+}_2\eta_s\to K^0\pi^+ \eta_s \right)\sin\phi,\\
\mathcal{A}\left(B^+ \to K^{*+}_2\eta^\prime\to K^0\pi^+ \eta^\prime \right)=\mathcal{A}\left(B^+ \to K^{*+}_2\eta_q\to K^0\pi^+ \eta_q \right)\sin\phi+\mathcal{A}\left(B^+ \to K^{*+}_2\eta_s\to K^0\pi^+ \eta_s \right)\cos\phi,
\en
where the mixing angle $\phi=39.3^\circ\pm1.0^\circ$.


\begin{thebibliography}{99}
\bibitem{lhcb3}
R.~Aaij \textit{et al.} [LHCb],
%``Amplitude analysis of the $B^+ \rightarrow \pi^+\pi^+\pi^-$ decay,''
Phys. Rev. D \textbf{101}, no.1, 012006 (2020)
[arXiv:1909.05212 [hep-ex]].	
\bibitem{lhcb1}
R.~Aaij \textit{et al.} [LHCb],
%``Amplitude analysis of $B^{\pm} \to \pi^{\pm} K^{+} K^{-}$ decays,''
Phys. Rev. Lett. \textbf{123}, no.23, 231802 (2019)
[arXiv:1905.09244 [hep-ex]].
\bibitem{lhcb2}
R.~Aaij \textit{et al.} [LHCb],
%``Amplitude analysis of $B^{0}_{s} \rightarrow K^{0}_{\textrm{S}} K^{\pm}\pi^{\mp}$ decays,''
JHEP \textbf{06}, 114 (2019)
[arXiv:1902.07955 [hep-ex]].
\bibitem{lhcb4}
R.~Aaij \textit{et al.} [LHCb],
%``Direct CP violation in charmless three-body decays of B{\ensuremath{\pm}} mesons,''
Phys. Rev. D \textbf{108}, no.1, 012008 (2023)
[arXiv:2206.07622 [hep-ex]].
\bibitem{lhcb5}
R.~Aaij \textit{et al.} [LHCb],
%``Observation of the decay $B_s^0 \to \overline{D}^0 K^+ K^-$,''
Phys. Rev. D \textbf{98}, no.7, 072006 (2018)
[arXiv:1807.01891 [hep-ex]].
\bibitem{lhcb6}
I.~Bezshyiko \textit{et al.} [LHCb],
%``Improved Measurement of CP Violation Parameters in Bs0{\textrightarrow}J/{\ensuremath{\psi}}K+K- Decays in the Vicinity of the {\ensuremath{\phi}}(1020) Resonance,''
Phys. Rev. Lett. \textbf{132}, no.5, 051802 (2024)
[arXiv:2308.01468 [hep-ex]].
\bibitem{babar1}
B.~Aubert \textit{et al.} [BaBar],
%``Dalitz-plot analysis of the decays $B^\pm \to K^\pm \pi^\mp \pi^\pm$,''
Phys. Rev. D \textbf{72}, 072003 (2005)
[erratum: Phys. Rev. D \textbf{74}, 099903 (2006)]
[arXiv:hep-ex/0507004 [hep-ex]].
\bibitem{babar2}
B.~Aubert \textit{et al.} [BaBar],
%``Dalitz plot analysis of the decay $B^\pm \to K^\pm K^\pm K^\mp$,''
Phys. Rev. D \textbf{74}, 032003 (2006)
[arXiv:hep-ex/0605003 [hep-ex]].
\bibitem{babar3}
B.~Aubert \textit{et al.} [BaBar],
%``Dalitz Plot Analysis of the Decay $B^0$ (anti-B0) $\to K^\pm \pi^\mp \pi^0$,''
Phys. Rev. D \textbf{78}, 052005 (2008)
[arXiv:0711.4417 [hep-ex]].
\bibitem{babar4}
B.~Aubert \textit{et al.} [BaBar],
%``Evidence for Direct CP Violation from Dalitz-plot analysis of $B^\pm \to K^\pm \pi^\mp \pi^\pm$,''
Phys. Rev. D \textbf{78}, 012004 (2008)
[arXiv:0803.4451 [hep-ex]].
\bibitem{babar5}
B.~Aubert \textit{et al.} [BaBar],
%``Dalitz Plot Analysis of B+- ---{\ensuremath{>}} pi+-pi+-pi-+ Decays,''
Phys. Rev. D \textbf{79}, 072006 (2009)
[arXiv:0902.2051 [hep-ex]].
\bibitem{babar6}
J.~P.~Lees \textit{et al.} [BaBar],
%``Study of CP violation in Dalitz-plot analyses of B0 ---{\ensuremath{>}} K+K-K0(S), B+ ---{\ensuremath{>}} K+K-K+, and B+ ---{\ensuremath{>}} K0(S)K0(S)K+,''
Phys. Rev. D \textbf{85}, 112010 (2012)
[arXiv:1201.5897 [hep-ex]].
\bibitem{belle1}
A.~Garmash \textit{et al.} [Belle],
%``Dalitz analysis of the three-body charmless decays B+ ---{\ensuremath{>}} K+ pi+ pi- and B+ ---{\ensuremath{>}} K+ K+ K-,''
Phys. Rev. D \textbf{71}, 092003 (2005)
[arXiv:hep-ex/0412066 [hep-ex]].
\bibitem{belle2}
A.~Garmash \textit{et al.} [Belle],
%``Evidence for large direct CP violation in B+- ---{\ensuremath{>}} rho(770)0K+- from analysis of the three-body charmless B+- ---{\ensuremath{>}}K+- pi+- pi-+ decay,''
Phys. Rev. Lett. \textbf{96}, 251803 (2006)
[arXiv:hep-ex/0512066 [hep-ex]].
\bibitem{belle3}
A.~Garmash \textit{et al.} [Belle],
%``Dalitz Analysis of Three-body Charmless B0 ---{\ensuremath{>}} K0 pi+ pi- Decay,''
Phys. Rev. D \textbf{75}, 012006 (2007)
[arXiv:hep-ex/0610081 [hep-ex]].
\bibitem{belle4}
J.~Dalseno \textit{et al.} [Belle],
%``Time-dependent Dalitz Plot Measurement of CP Parameters in B0 ---{\ensuremath{>}} K0(s) pi+ pi- Decays,''
Phys. Rev. D \textbf{79}, 072004 (2009)
[arXiv:0811.3665 [hep-ex]].
\bibitem{lhcbnew}
R.~Aaij \textit{et al.} [LHCb],
%``Amplitude analysis of $B^+ \!\to K^+ π^+ π^-$ decays,''
[arXiv:2608.12612 [hep-ex]].	
%\cite{BaBar:2012wep}
\bibitem{Bhat}
B.~Bhattacharya, M.~Gronau and J.~L.~Rosner,
Phys. Lett. B \textbf{726}, 337 (2013)
[arXiv:1306.2625 [hep-ph]].
\bibitem{Gronau}
M.~Gronau,
Phys. Lett. B \textbf{727}, 136 (2013)
[arXiv:1308.3448 [hep-ph]].
\bibitem{xu}
D.~Xu, G.~N.~Li and X.~G.~He, Phys. Lett. B \textbf{728}, 579 (2014)
[arXiv:1311.3714 [hep-ph]].
\bibitem{Gronau2}
M.~Gronau and J.~L.~Rosner, Phys. Rev. D \textbf{72}, 094031 (2005)
[arXiv:hep-ph/0509155 [hep-ph]].
\bibitem{Engelhard}
G.~Engelhard and G.~Raz,
Phys. Rev. D \textbf{72}, 114017 (2005)
[arXiv:hep-ph/0508046 [hep-ph]].
\bibitem{Imbeault}
M.~Imbeault and D.~London,
Phys. Rev. D \textbf{84}, 056002 (2011)
[arXiv:1106.2511 [hep-ph]].
\bibitem{He}
X.~G.~He, G.~N.~Li and D.~Xu,
Phys. Rev. D \textbf{91}, 014029 (2015)
[arXiv:1410.0476 [hep-ph]].
\bibitem{Zhou}
S.~H.~Zhou, R.~H.~Li, Z.~Y.~Wei and C.~D.~Lu,
Phys. Rev. D \textbf{104}, 116012 (2021)
[arXiv:2107.11079 [hep-ph]].
\bibitem{Zhou1}
J.~Ou-Yang, R.~H.~Li and S.~H.~Zhou,
Phys. Rev. D \textbf{112}, no.5, 056005 (2025)
doi:10.1103/vl97-y4ql
[arXiv:2506.14675 [hep-ph]].
\bibitem{Krankl}
S.~Kr\"ankl, T.~Mannel and J.~Virto,
Nucl. Phys. B \textbf{899}, 247-264 (2015)
[arXiv:1505.04111 [hep-ph]].
\bibitem{Cheng}
H.~Y.~Cheng, C.~K.~Chua and Z.~Q.~Zhang,
Phys. Rev. D \textbf{94}, 094015 (2016)
[arXiv:1607.08313 [hep-ph]].
\bibitem{Li}
Y.~Li,
Phys. Rev. D \textbf{89}, 094007 (2014)
[arXiv:1402.6052 [hep-ph]].
\bibitem{Cheng2007}
H.~Y.~Cheng, C.~K.~Chua and A.~Soni,
Phys. Rev. D \textbf{76}, 094006 (2007)
[arXiv:0704.1049 [hep-ph]].
\bibitem{Klein}
R.~Klein, T.~Mannel, J.~Virto and K.~K.~Vos,
JHEP \textbf{10}, 117 (2017)
[arXiv:1708.02047 [hep-ph]].
\bibitem{zhao}
Y. C. Zhao, Z. Q. Zhang, Z. Y. Zhang, Z. J. Sun and Q. B. Meng, Chin. Phys. C {\bf47}, 073104 (2023) [arXiv:2304.13286 [hep-ph]].
\bibitem{zhang}
Z. Q. Zhang, Y. C. Zhao, Z. L. Guan, Z. J. Sun, Z. Y. Zhang and K. Y. He, Chin. Phys. C {\bf46}, 123105 (2022) [arXiv:2207.02043 [hep-ph]].
\bibitem{zhang2}
Z.~Q.~Zhang and H. X. Guo,
Eur. Phys. J. C {\bf79}, 59 (2019)
[arXiv:1812.11372 [hep-ph]].
\bibitem{Liy}
Y.~Li, W.~F.~Wang, A.~J.~Ma and Z.~J.~Xiao,
Eur. Phys. J. C \textbf{79}, 37 (2019)
[arXiv:1809.09816 [hep-ph]].
\bibitem{wangwf}
W.~F.~Wang and H.~n.~Li,
%``Quasi-two-body decays $B\to K\rho\to K\pi\pi$ in perturbative QCD approach,''
Phys. Lett. B \textbf{763}, 29-39 (2016)
[arXiv:1609.04614 [hep-ph]].
\bibitem{Chen:2004az}
C.~H.~Chen and H.~n.~Li, Phys. Rev. D \textbf{70}, 054006 (2004) [arXiv:hep-ph/0404097].
\bibitem{Chen:2002th}
C.~H.~Chen and H.~n.~Li,
Phys. Lett. B \textbf{561}, 258 (2003)
[arXiv:hep-ph/0209043].
\bibitem{Liya}
Y.~Li, A.~J.~Ma, Z.~Rui, W.~F.~Wang and Z.~J.~Xiao,
%``Quasi-two-body decays $B_{(s)}\to P f_2(1270)\to P\pi\pi$ in the perturbative QCD approach,''
Phys. Rev. D \textbf{98}, no.5, 056019 (2018)
doi:10.1103/PhysRevD.98.056019
[arXiv:1807.02641 [hep-ph]].
\bibitem{Fang}
W.~S.~Fang, Z.~T.~Zou and Y.~Li,
%``Phenomenological analysis of the quasi-two-body B{\textrightarrow}D(R{\textrightarrow})K{\ensuremath{\pi}} decays in PQCD approach,''
Phys. Rev. D \textbf{108}, no.11, 113007 (2023)
[arXiv:2311.17678 [hep-ph]].
\bibitem{Zouzt}
Z.~T.~Zou, Y.~Li, Q.~X.~Li and X.~Liu,
%``Resonant contributions to three-body $B\rightarrow KKK$ decays in perturbative QCD approach,''
Eur. Phys. J. C \textbf{80}, 394 (2020)
[arXiv:2003.03754 [hep-ph]].
\bibitem{aaij}
R. Aaij \textit{et al.} [LHCb Collaboration], Phys. Rev. D {\bf92}, 012012 (2015) [arXiv:1505.01505 [hep-ex]].
\bibitem{rbw2}
R. Aaij \textit{et al.} [LHCb Collaboration], Phys. Rev. D {\bf94}, 072001 (2016) [arXiv:1608.01289 [hep-ex]].
\bibitem{rbw3}
R. Aaij \textit{et al.} [LHCb Collaboration], Phys. Rev. D {\bf91}, 092002 (2015) [arXiv:1503.02995 [hep-ex]].
\bibitem{huaj}
J.~Hua \textit{et al.} [Lattice Parton],
%``Pion and Kaon Distribution Amplitudes from Lattice QCD,''
Phys. Rev. Lett. \textbf{129}, no.13, 132001 (2022)
[arXiv:2201.09173 [hep-lat]].
\bibitem{Zouzt1}
Z.~T.~Zou, X.~Yu and C.~D.~Lu,
Phys. Rev. D \textbf{86}, 094015 (2012)
[arXiv:1203.4120 [hep-ph]].
\bibitem{heff}
G. Buchalla, A. J. Buras and M. E. Lautenbacher, Rev. Mod. Phys. {\bf68}, 1125 (1996) [arXiv:hep-ph/9512380].
\bibitem{pdg24}
F. Takahashi \textit{et al.} (Particle Data Group), Int. J. Mod. Phys. A {\bf41}, 2630011 (2026).
\bibitem{Cheng2010}
H.~Y.~Cheng and K.~C.~Yang,
%``Charmless Hadronic B Decays into a Tensor Meson,''
Phys. Rev. D \textbf{83}, 034001 (2011)
[arXiv:1010.3309 [hep-ph]].
\bibitem{kim}
C.~S.~Kim, J.~P.~Lee and S.~Oh,
Phys. Rev. D \textbf{67}, 014002 (2003).
\end{thebibliography}
\end{document}